\documentclass[11pt]{article}
\usepackage{multirow}
\usepackage[margin=2.5cm]{geometry}
\usepackage{amsmath,amssymb}
\usepackage{booktabs}
\usepackage[authoryear,round]{natbib}
\usepackage[hidelinks]{hyperref}
\usepackage{graphicx}
\usepackage{setspace}
\usepackage{authblk}
\usepackage{xcolor}

\newcommand{\Ntot}{N_{\mathrm{tot}}}
\newcommand{\Bin}{\operatorname{Bin}}
\newcommand{\Gam}{\operatorname{Gamma}}
\newcommand{\Beta}{\operatorname{Beta}}
\newcommand{\Mzero}{\mathcal{M}_{0}}
\newcommand{\Mml}{\mathcal{M}_{\mathrm{ML}}}
\newcommand{\Mpl}{\mathcal{M}_{\mathrm{PL}}}
\newcommand{\Mex}{\mathcal{M}_{\mathrm{EX}}}
\newcommand{\Rhat}{\widehat{R}}
\newcommand{\WAIC}{\mathrm{WAIC}}
\newcommand{\DT}{D_{3}}

\newcommand{\Ms}{\mathcal{M}_{\mathrm{PL}}^{\mathrm{S}}}
\newcommand{\Mc}{\mathcal{M}_{\mathrm{PL}}^{\mathrm{C}}}
\newcommand{\Msc}{\mathcal{M}_{\mathrm{PL}}^{\mathrm{SC}}}

\title{Spatially structured risk perception for behavioural change in metapopulation 
epidemic models}
\author[1,*]{Yicheng Mao}
\author[1,2]{Rob Deardon}
\affil[1]{Department of Mathematics and Statistics, University of Calgary, 2500 University Drive NW, Calgary, Alberta T2N 1N4, Canada}
\affil[2]{Faculty of Veterinary Medicine, University of Calgary, 3280 Hospital Drive NW, Calgary, Alberta T2N 4Z6, Canada}
\affil[*]{Correspondence: \href{mailto:yicheng.mao1@ucalgary.ca}{yicheng.mao1@ucalgary.ca}}
\date{}

\begin{document}
\maketitle
\begin{abstract}
Epidemics change the behaviour of the people and institutions they affect, and these behavioural responses feed back on transmission. A behavioural response mechanism can be characterised by its strength, by how long past information is remembered, and by where that information comes from. Epidemic models incorporating behavioural change have so far focused on estimating strength and memory from outbreak data and usually drive the behavioural response with a risk signal shared by the whole population. We develop a metapopulation model in which each subpopulation or ``patch'' has its own alarm function, which converts perceived risk of infection into a behavioural response. The perceived risk in each patch is a weighted mix of epidemic information from the patch itself and from the rest of the population. We estimate this weight together with the other epidemiological and behavioural change parameters within a Bayesian inferential framework. In simulations this weight is identified from differences in the timing of the behavioural response across patches and is estimated most precisely when the behavioural response is strong. We show that we can identify the generating model using the WAIC, and we explore the effects of ignoring and misspecifying behavioural changes and memory mechanisms.
We apply our modelling framework to data from the 2001 foot-and-mouth disease epidemic in Cumbria, England, where the culling of livestock on infected farms accelerated as the epidemic grew. We show that this acceleration is best explained as a behavioural response to reports across the county with long memory, with global reports being more important than parish-level reports.
\end{abstract}


\section{Introduction}\label{sec:intro}

During an epidemic, people and institutions respond to the information they receive about the speed and severity of the outbreak. 
Individuals typically reduce contacts and adopt protective measures when they perceive a higher risk of infection, and control programs may be extended or intensified as cases increase. These behavioural responses feed back on transmission and alter the size, timing and shape of an epidemic \citep{funk2010,bauch2013,verelst2016,weitz2020}, and models that leave out the effect of behavioural change can result in misleading parameter estimates, forecasts and conclusions \citep{funk2009,eksin2019}. Behavioural change epidemic models have been developed to link the behavioural response to a measure of perceived risk, usually built from recent incidence or prevalence \citep{donofrio2009,perra2011}.

A behavioural response to an epidemic can be characterised along three dimensions. The first is its strength, which is how much the behavioural response changes for a given level of perceived risk \citep{ward2023bayesian}. The second is its memory, which is how long past information continues to shape the behavioural response \citep{mao2026Identifying}. The third is the spatial source of the information. In a metapopulation, a population divided into patches such as towns, counties or parishes \citep{grenfell1997,keeling2008}, a behavioural response can follow cases in the same patch, cases elsewhere, or both. A behavioural response driven by local information rises first where the epidemic first arrives and varies across space as the epidemic spreads. A behavioural response driven by information from the whole population rises at the same time everywhere, regardless of the state of the epidemic locally. Theoretical studies have shown that this distinction can
change the course of an epidemic \citep{funk2009,wu2012}.

Individual-level models (ILMs) describe transmission between individuals at known locations, which makes them a natural setting for studying behavioural responses that vary across space. They give the probability that each susceptible individual is infected at each time step as a function of covariates and the states of other individuals \citep{deardon2010}. Within ILMs, the first two dimensions of behavioural response have already been considered. \citet{ward2025} added an alarm function that maps a population-level measure of the epidemic, such as infection prevalence, to a reduction in the infection probability, which allows the strength of the behavioural response to be estimated from outbreak data. \citet{mao2026} extended the alarm function to incorporate a memory mechanism that weights epidemic information observed at earlier time steps. In both frameworks the whole population receives one shared risk signal, so the spatial source of the behavioural response is set by the specification of the population.

In this paper, we make the spatial source of a behavioural response an estimable quantity. We adapt behavioural change ILMs to suit a spatial metapopulation framework and give each patch its own alarm function, driven by a weighted mix of epidemic information from the patch itself and from the rest of the population. We estimate this weight jointly with other model parameters within a Bayesian inferential framework. A simulation study is carried out to examine whether these quantities can be recovered, which features of the data allow us to successfully estimate the local-global weight on local information, and what is lost when the effect of longer term memory is ignored or the alarm function family is misspecified. We then apply our framework to data from the 2001 foot-and-mouth disease (FMD) epidemic in Cumbria, England, where the culling of livestock on infected farms by the control program accelerated, with a view to estimating the culling-based behavioural response to reported cases.

The rest of the paper is organised as follows. Section~\ref{sec:methods} presents the model and the Bayesian inferential framework. Section~\ref{sec:sim} reports a simulation study exploring parameter recovery, model selection and the effect of misspecifying the memory mechanism. Section~\ref{sec:app} applies the framework to data from the 2001 FMD epidemic in Cumbria. Section~\ref{sec:disc} discusses the results and possible extensions.

\section{Methods}\label{sec:methods}

\subsection{Metapopulation adaptation of individual-level models}\label{sec:ilm}

\citet{deardon2010} proposed a class of individual-level models (ILMs) of disease transmission in which infection probabilities are defined over discrete time steps using data recorded for each individual. An event assigned to time step $t \in \mathbb{Z}^{+}$ is interpreted as having occurred within the continuous time interval $[t,t+1)$. We work within the susceptible-infectious-removed (SIR) framework, in which each individual is susceptible, infectious or removed at each time step and moves only forward through these states. In the general ILM of \citet{deardon2010}, a susceptible individual $k$ is infected at time $t$ with probability
\begin{equation}\label{eq:ilmgeneral}
P(k,t)=1-\exp\Bigl[-\Omega_S(k)\sum_{l\in\mathcal{I}(t)}\Omega_T(l)\,\mathcal{K}(k,l)-\epsilon(k,t)\Bigr],
\end{equation}
where $\mathcal{I}(t)$ is the set of infectious individuals at time $t$, $\Omega_S(k)$ and $\Omega_T(l)$ are susceptibility and transmissibility functions, $\mathcal{K}(k,l)$ is an infection kernel and $\epsilon(k,t)$ is a spark term for infections not otherwise explained by the model.

We use a two-level adaptation of Eq.~\eqref{eq:ilmgeneral} for a population divided into $n$ spatial patches. Let patch $i$ contain $N_i$ individuals, so the total population is $\Ntot=\sum_{i=1}^{n}N_i$, and let $d_{ij}$ be the Euclidean distance between the centroids of patches $i$ and $j$. We assume the infection probability of a susceptible individual in patch $i$ depends on the proportion of infectious individuals in its own patch and in the other patches, so that
\begin{equation}\label{eq:ilm}
P_i(t)=1-\exp\{-h_i(t)\},\qquad h_i(t)=\alpha_0\,\frac{I_i(t)}{N_i}+\alpha_1\sum_{j\neq i}d_{ij}^{-\beta}\,\frac{I_j(t)}{N_j},
\end{equation}
where $I_i(t)$ is the number of infectious individuals in patch $i$ at time $t$. The parameter $\alpha_0>0$ governs transmission within a patch, $\alpha_1>0$ governs transmission between patches, and $\beta>0$ controls how fast between-patch transmission decreases with distance (Figure~\ref{fig:model}A).  Since all susceptible individuals in a patch share the same infection probability, the number of new infections $Y_i(t)$ in patch $i$ at time $t$ follows
\begin{equation}\label{eq:binom}
Y_i(t)\mid\mathcal{H}(t)\sim\Bin\bigl(S_i(t),\,P_i(t)\bigr),
\end{equation}
where $S_i(t)$ is the number of susceptible individuals in patch $i$ and $\mathcal{H}(t)$ is the epidemic history up to time $t$. We assume a fixed and known infectious period $\gamma$ that is identical for all individuals, so that an individual infected at time $t$ is infectious from $t+1$ to $t+\gamma$ and is removed afterwards. 
The states $S_i(t)$ and $I_i(t)=\sum_{k=1}^{\gamma}Y_i(t-k)$ are then deterministic functions of the incidence series and the initial conditions.

\subsection{Behavioural change individual-level models with memory mechanisms}
\label{sec:bcilm}

\citet{ward2025} extended ILMs to a framework of behavioural change ILMs
(BC-ILMs) by adding an alarm function that represents the perceived risk of
infection. The alarm function takes a perceived risk signal $\psi(t)$ as its
input, and we write $A(t) \in [0, 1)$ for its value at time $t$, which we call
the alarm level. The alarm level can act on different parts of the model.
When it scales the susceptibility of individuals, Eq.~\eqref{eq:ilmgeneral} becomes
\begin{equation}
  P(k, t) = 1 - \exp\Bigl[ -\Omega_S(k)\, \{1 - A(t)\}
    \sum_{l \in \mathcal{I}(t)} \Omega_T(l)\, \mathcal{K}(k, l)
    - \epsilon(k, t) \Bigr].
  \label{eq:bcilm}
\end{equation}
The alarm level reflects the strength of the behavioural response and lowers
the infection probability as it increases. When $A(t) = 0$,
Eq.~\eqref{eq:bcilm} reduces to Eq.~\eqref{eq:ilmgeneral}.

Following \citet{ward2025}, we use the exponential alarm function
\begin{equation}
  A(t) = 1 - \exp\{-\psi(t)/\kappa\}, \qquad \kappa > 0.
  \label{eq:alarm}
\end{equation}
A smaller $\kappa$ gives a stronger behavioural response to the same risk signal.
In \citet{ward2025}, $\psi(t)$ is constructed from epidemic information, such
as prevalence or incidence, over a fixed window that is chosen in advance.
\citet{mao2026} extended this framework by incorporating memory mechanisms
into the risk signal. Here, we use their weighted-sum form of the risk signal,
\begin{equation}
  \psi(t) = \sum_{k=1}^{t} w_k\, \frac{Y(t-k)}{N_{\mathrm{tot}}},
  \label{eq:signal-pop}
\end{equation}
where $Y(t) = \sum_i Y_i(t)$. The weights $w_k$ describe the memory of the
behavioural response, that is, how much incidence observed $k$ time steps
earlier contributes to the present risk signal. In both frameworks the risk
signal is treated as a single population-level time series shared by all
individuals.

We use three memory mechanisms. The memoryless mechanism keeps only the most
recent observation, so earlier time steps do not contribute to the risk signal,
\begin{equation}
  w_k =
  \begin{cases}
    1, & k = 1,\\
    0, & k \geq 2.
  \end{cases}
  \label{eq:w-ml}
\end{equation}
The power-law decay mechanism discounts past observations with a heavy tail,
\begin{equation}
  w_k = k^{-\lambda_{\mathrm{P}}},
  \label{eq:w-pl}
\end{equation}
and the exponential decay mechanism discounts past observations faster, with
a faster decaying tail,
\begin{equation}
  w_k = \exp\{-\lambda_{\mathrm{E}}(k-1)\},
  \label{eq:w-ex}
\end{equation}
with decay parameters $\lambda_{\mathrm{P}} > 0$ and
$\lambda_{\mathrm{E}} > 0$, respectively. 
A larger value of $\lambda_{\mathrm{P}}$ or $\lambda_{\mathrm{E}}$ makes $w_k$ fall faster with $k$, so $\lambda_{\mathrm{P}}$ and $\lambda_{\mathrm{E}}$ can be viewed as the rate at which past information is forgotten. Under all three mechanisms $w_1 = 1$, so the decay parameters only set the weight of earlier observations relative to the most recent one.
The same value of
$\lambda_{\mathrm{P}}$ and $\lambda_{\mathrm{E}}$ implies different decay under
the power-law and exponential mechanisms. Following \citet{mao2026}, we
compare them through the $\ell$-day decay level $D_\ell = w_\ell / w_1$, which
is the contribution of incidence observed $\ell$ time steps earlier relative to
the most recent observation. Under the power-law mechanism
$D_\ell = \ell^{-\lambda_{\mathrm{P}}}$, and under the exponential mechanism
$D_\ell = e^{-\lambda_{\mathrm{E}}(\ell-1)}$. As in \citet{mao2026}, we use the three-day decay level $D_3$
throughout, with $D_3 = 0$ for the memoryless mechanism.

\subsection{Spatially structured behavioural change}
\label{sec:spatial-bc}

\begin{figure}[h!]
\centering
\includegraphics[width=\textwidth]{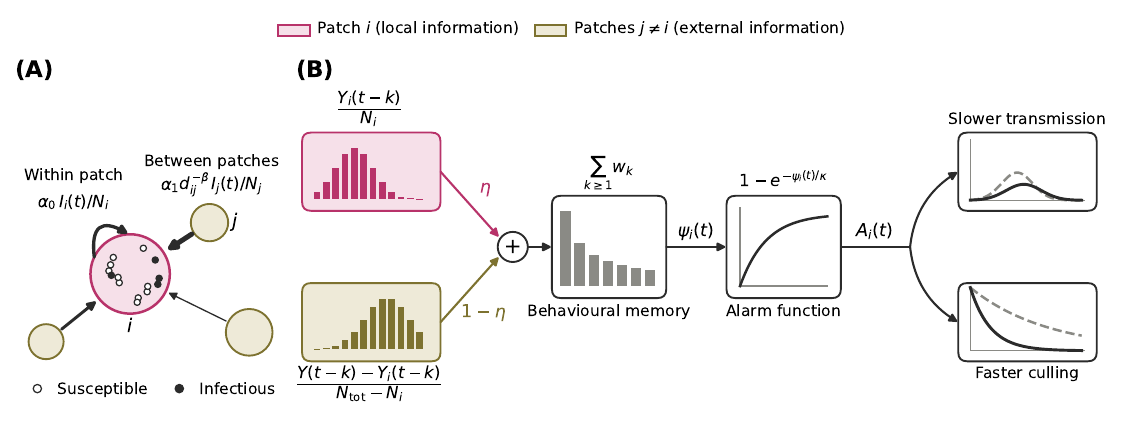}
\caption{Structure of the metapopulation model with spatially structured
behavioural change. (A) Transmission to a
susceptible individual in patch $i$. Infectious individuals in patch $i$
contribute through $\alpha_0$ and infectious individuals in another patch $j$
contribute through $\alpha_1 d_{ij}^{-\beta}$ (Eq.~\eqref{eq:ilm}).
(B) Construction of the alarm level in patch $i$. The per-capita incidence in
patch $i$ (local information) and in all other patches combined (external
information) are weighted by $\eta$ and $1-\eta$ and accumulated over past
time steps with the memory weights $w_k$ to give the risk signal $\psi_i(t)$
of Eq.~\eqref{eq:signal}. The alarm function of Eq.~\eqref{eq:bc-metapop}
maps $\psi_i(t)$ to the alarm level $A_i(t)$. In the simulation study the
alarm level lowers the infection probability of Eq.~\eqref{eq:bc-metapop},
and in the FMD application it does this by increasing the daily probability that the livestock on reported farms are culled (Section~\ref{sec:fmdmodel}). In the two
right-hand boxes, dashed lines show the process without behavioural change
($A_i(t)=0$) and solid lines show it with behavioural change
($A_i(t)>0$).}\label{fig:model}
\end{figure}

Here, we extend our spatial metapopulation model to incorporate BC effects.
This involves two changes to the BC-ILM of Eqs.~\eqref{eq:bcilm} to
\eqref{eq:signal-pop}. First, we let each patch $i$ have its own alarm level,
$A_i(t)$, so that
\begin{equation}
  P_i(t) = 1 - \exp\bigl[-\{1 - A_i(t)\}\, h_i(t)\bigr], \qquad
  A_i(t) = 1 - \exp\{-\psi_i(t)/\kappa\}.
  \label{eq:bc-metapop}
\end{equation}
Second, we
let the risk signal of patch $i$ be a weighted mix of epidemic information
from patch $i$ and from the other patches, so that
\begin{equation}
  \psi_i(t) = \sum_{k=1}^{t} w_k \left[
    \eta\, \frac{Y_i(t-k)}{N_i}
    + (1-\eta)\, \frac{Y(t-k) - Y_i(t-k)}{N_{\mathrm{tot}} - N_i}
  \right].
  \label{eq:signal}
\end{equation}
In the square brackets, $\frac{Y_i(t-k)}{N_i}$ is the per-capita incidence in patch
$i$, which we refer to as local information, and
$\frac{Y(t-k) - Y_i(t-k)}{N_{\mathrm{tot}} - N_i}$ is the per-capita incidence in
all other patches combined, which we refer to as external information. The parameter $\eta \in [0, 1]$ is the weight on local
information, which we refer to as the spatial weight. When $\eta = 1$, the
risk signal depends only on local information, and when $\eta = 0$, it depends
only on external information. Therefore, $\eta$ can be used to measure the
degree to which risk perception is spatially structured
(Figure~\ref{fig:model}B). In the application of
Section~\ref{sec:app}, we use the alarm level to modify a different
part of the epidemic process, namely the daily probability that the livestock on a reported infected farm are culled (Eq.~\eqref{eq:cull}).

Substituting each of the memory mechanisms of Eqs.~\eqref{eq:w-ml} to
\eqref{eq:w-ex} into Eq.~\eqref{eq:signal}, and the resulting risk signal into
Eq.~\eqref{eq:bc-metapop}, results in three models. The memoryless model,
$\mathcal{M}_{\mathrm{ML}}$, has parameters $\alpha_0$, $\alpha_1$, $\beta$,
$\kappa$ and $\eta$. The power-law memory model, $\mathcal{M}_{\mathrm{PL}}$,
has the additional parameter $\lambda_{\mathrm{P}}$, and the exponential
memory model, $\mathcal{M}_{\mathrm{EX}}$, has the additional parameter
$\lambda_{\mathrm{E}}$. We refer to $\mathcal{M}_{\mathrm{PL}}$ and
$\mathcal{M}_{\mathrm{EX}}$ as the models with memory. We also consider a
baseline model, $\mathcal{M}_0$, which does not include BC effects and is
given by Eq.~\eqref{eq:ilm} with parameters $\alpha_0$, $\alpha_1$ and
$\beta$.

\subsection{Bayesian inference}\label{sec:inference}

At time $t$ the conditional likelihood is the product of the infection probabilities of individuals who become infected and the probabilities of remaining uninfected for those who stay susceptible. With the patch-level infection probabilities of Eq.~\eqref{eq:bc-metapop}, the conditional likelihood is given by
\begin{equation}\label{eq:liksteps}
f_t(\mathcal{D}\mid\Theta)=\prod_{i=1}^{n}f_{it}(\Theta),\qquad f_{it}(\Theta)=P_i(t)^{Y_i(t)}\{1-P_i(t)\}^{S_i(t)-Y_i(t)},
\end{equation}
where $\Theta$ is the set of model parameters and $\mathcal{D}$ the observed epidemic data. 
The full likelihood is $f(\mathcal{D}\mid\Theta)=\prod_{t=0}^{T-1}f_t(\mathcal{D}\mid\Theta)$, where $T$ is the final time step. Placing a prior $p(\Theta)$ on the parameters gives the posterior $\pi(\Theta\mid\mathcal{D})\propto f(\mathcal{D}\mid\Theta)\,p(\Theta)$.

We sample from the posterior by Markov chain Monte Carlo (MCMC), using an adaptive random-walk Metropolis algorithm \citep{haario2001,roberts2009} that updates all parameters jointly on an unconstrained scale (log for positive parameters, logit for parameters in $(0,1)$). 
The proposal covariance is the scaled running covariance of the chain mixed with a small fixed-scale component, and its global scale is tuned towards an acceptance rate of 0.234 \citep{roberts1997,andrieu2008}. Adaptation stops at the end of the burn-in, so the retained draws come from a fixed Metropolis kernel. We assess convergence with the rank-normalised split-$\Rhat$ and the bulk and tail effective sample sizes (ESS) of \citet{vehtari2021}, and report posterior medians with equal-tailed 95\% credible intervals.

We compare models with the widely applicable information criterion (WAIC) of \citet{watanabe2010}. We take each patch and time step $(i,t)$ as an observation unit, with likelihood contribution $f_{it}(\Theta)$ from Eq.~\eqref{eq:liksteps}. Given posterior draws $\Theta^{(1)},\dots,\Theta^{(B)}$, the WAIC is given by
\begin{equation}\label{eq:waic}
\WAIC=-2\sum_{i,t}\left[\log\left(\frac{1}{B}\sum_{b=1}^{B}f_{it}\bigl(\Theta^{(b)}\bigr)\right)-\operatorname{Var}_{b}\bigl\{\log f_{it}\bigl(\Theta^{(b)}\bigr)\bigr\}\right].
\end{equation}
Summed over units, the first term in square brackets gives the log pointwise predictive density and the second gives the effective number of parameters \citep{gelman2014,vehtari2017}. A lower WAIC indicates better expected predictive accuracy.

We also assess models with posterior predictive checks. We simulate one epidemic from each of a set of posterior draws and compare the simulated counts with the observed ones. For an observed count $y$ we summarise the predictive distribution by its median $m$ and its central $(1-\delta_g)$ intervals $(L_g,U_g)$, $g=1,\dots,G$. The weighted interval score (WIS) of \citet{bracher2021} is then given by
\begin{equation}\label{eq:wis}
\begin{aligned}
\mathrm{WIS}&=\frac{1}{G+1/2}\Bigl(\frac{1}{2}\,|y-m|+\sum_{g=1}^{G}\frac{\delta_g}{2}\,\mathrm{IS}_g\Bigr),\\
\mathrm{IS}_g&=(U_g-L_g)+\frac{2}{\delta_g}(L_g-y)\,\mathbf{1}(y<L_g)+\frac{2}{\delta_g}(y-U_g)\,\mathbf{1}(y>U_g),
\end{aligned}
\end{equation}
where $\mathrm{IS}_g$ is the interval score of $(L_g,U_g)$. We use $\delta_g\in\{0.02,\allowbreak 0.05,\allowbreak 0.1,\allowbreak 0.2,\allowbreak 0.3,\allowbreak 0.4,\allowbreak 0.5,\allowbreak 0.6,\allowbreak 0.7,\allowbreak 0.8,\allowbreak 0.9\}$, so that $G=11$. Lower values of the WIS indicate better agreement between the predictive distribution and the observation.

All computations were implemented in Python, with the likelihoods, simulators and sampler compiled with Numba \citep{lam2015}. Code is available at \url{https://github.com/YichengMao98/BC-Metapopulation}.

\section{Simulation study}\label{sec:sim}

In this section, we use simulation experiments to examine whether the parameters in our BC metapopulation model can be recovered, and how recovery of $\eta$ changes with memory length and alarm strength. We also examine whether we can correctly select the generating model using the WAIC and how a misspecified memory mechanism affects prediction. Section~\ref{sec:simsetup} describes the simulation settings, Section~\ref{sec:simresults} reports the recovery of the parameters and Section~\ref{sec:misspec} reports model misspecification and selection.

\subsection{Simulation setup}\label{sec:simsetup}

\begin{figure}[h!]
\centering
\includegraphics[width=\textwidth]{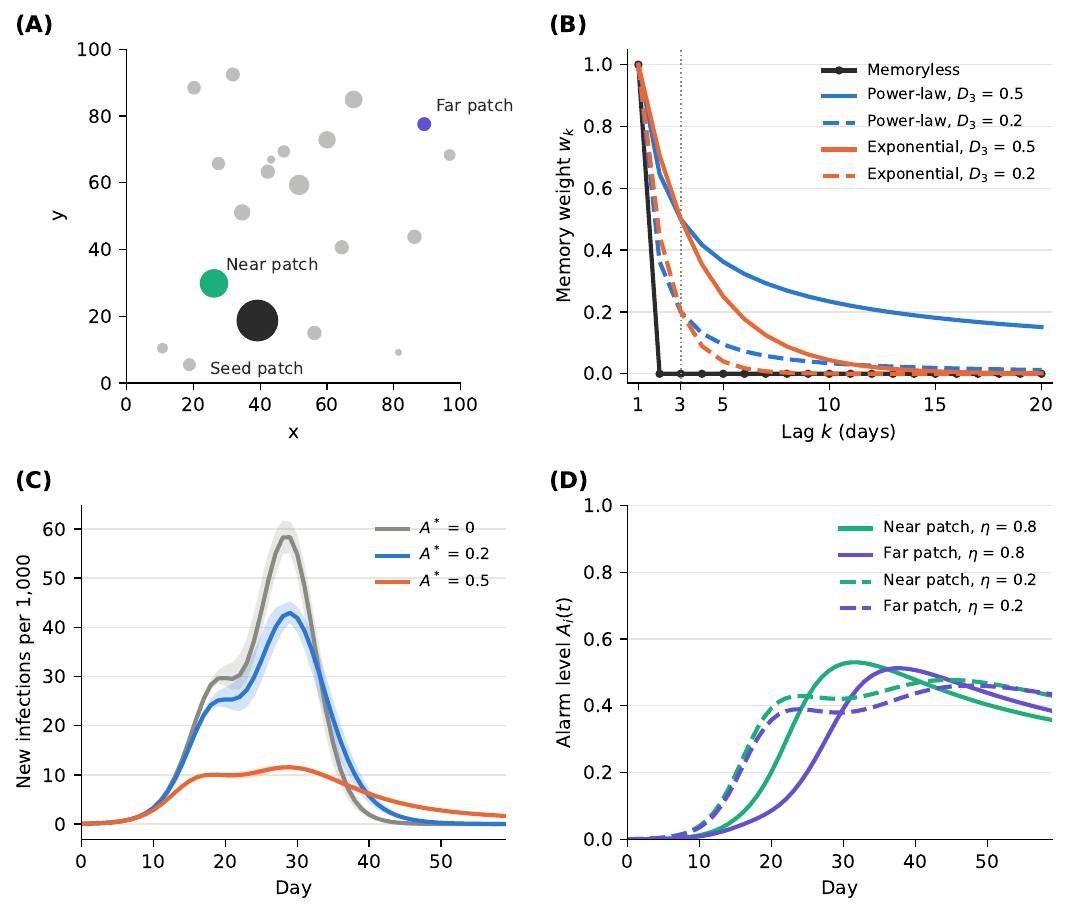}
\caption{Simulation setting. (A) Locations of the 20 patches, with marker area proportional to population size. The seed patch is shown in black and the near and far patches used in panel D are coloured. (B) Memory weights $w_k$ for the memoryless mechanism and for the power-law and exponential mechanisms at $\DT=0.5$ and $\DT=0.2$. The dotted line marks lag 3. (C) Daily new infections per 1{,}000 individuals in the whole population for $A^*=0$ (no behavioural change), $A^*=0.2$ and $A^*=0.5$, with power-law memory, $\DT=0.5$ and $\eta=0.5$. (D) Alarm level $A_i(t)$ in the near and far patches for $\eta=0.8$ and $\eta=0.2$, with power-law memory, $\DT=0.5$ and $A^*=0.5$. Lines in C and D are means over 100 simulated epidemics, and bands in C are 95\% intervals.}\label{fig:simsetup}
\end{figure}

Table~\ref{tab:simset} lists the settings of the simulation study and Figure~\ref{fig:simsetup} illustrates them. The population consists of $n=20$ patches placed uniformly at random in a $100\times100$ square (Figure~\ref{fig:simsetup}A). Patch sizes are proportional to independent log-normal draws with log-scale standard deviation 0.6. They are rescaled to a total of $\Ntot=4{,}000{,}000$ and rounded down, and the remainder is added to the largest patch, so that the largest patch has 1{,}128{,}975 individuals and the smallest has 33{,}177. Coordinates and sizes are generated once and shared by all scenarios. Supplementary Section~S1 repeats the recovery study with a different layout for each simulated epidemic. Each epidemic starts at $t=0$ with 300 infectious individuals in the largest patch, which we call the seed patch, and runs for $T=60$ days. The transmission parameters $\alpha_0=0.7$, $\alpha_1=0.2$ and $\beta=1.5$ are the same in all scenarios. Without behavioural change, the mean final attack rate over 100 simulated epidemics is 0.836 (95\% interval 0.836 to 0.837), and incidence peaks around day 29.

The scenarios vary the three components of the risk signal, which are the memory length, the alarm strength and the weight $\eta$ on local information. Memory length is set through the three-day decay level $\DT$. For the power-law and exponential mechanisms we use $\DT=0.5$ and $\DT=0.2$ and set $\lambda_{\mathrm{P}}$ and $\lambda_{\mathrm{E}}$ to match (Table~\ref{tab:simcal}). Figure~\ref{fig:simsetup}B shows the resulting weights. Curves with the same $\DT$ pass through the same point at lag 3 and separate in the tail. Under $\DT=0.5$ the weight at lag 14 is 0.19 for the power-law mechanism and 0.01 for the exponential mechanism.

Alarm strength is set through the peak of the population-weighted mean alarm level,
\begin{equation}\label{eq:abar}
A^{*}=\max_{t}\ \frac{1}{\Ntot}\sum_{i=1}^{n}N_i\,A_i(t).
\end{equation}
We use $A^*=0.2$ and $A^*=0.5$, where the latter halves transmission at the peak of the alarm level. For each combination of memory mechanism, $\DT$ and $A^*$ we find $\kappa$ by bisection on $\log\kappa$ over $[10^{-6},10]$ with 40 steps, such that the mean of $A^{*}$ over 50 simulated epidemics with $\eta=0.5$ equals the target. All values of $\eta$ within a combination share this $\kappa$, so that only $\eta$ varies within a combination (Table~\ref{tab:simcal}). Figure~\ref{fig:simsetup}C shows the effect of the alarm function on the epidemic. With power-law memory, $\DT=0.5$ and $\eta=0.5$, the mean final attack rate falls from 0.836 without behavioural change to 0.742 (95\% interval 0.741 to 0.743) at $A^*=0.2$ and 0.35 (0.344 to 0.346) at $A^*=0.5$.

We use $\eta\in\{0.2,0.5,0.8\}$. Figure~\ref{fig:simsetup}D shows how $\eta$ shapes the alarm level in two patches at distances 17 and 77 from the seed patch. With $\eta=0.2$ the alarm level in both patches follows incidence in the whole population and reaches 0.2 on day 16 in both. With $\eta=0.8$ the alarm level follows local incidence and reaches 0.2 on day 20 in the near patch and on day 25 in the far patch. These differences in timing across patches carry the information about $\eta$ in the data.

For $\Mpl$ and $\Mex$, we consider combinations of the three values of $\eta$, the two values of $\DT$ and the two values of $A^*$, which gives 12 scenarios per model. For $\Mml$, we consider combinations of the three values of $\eta$ and the two values of $A^*$, which gives 6 scenarios. For each of the 30 scenarios we simulate 100 epidemics and fit the generating model to each, which gives 3{,}000 MCMC analyses. The priors and MCMC settings are listed in Table~\ref{tab:simset}. An MCMC analysis is classed as converged when the largest $\Rhat$ over its parameters is at most 1.01 and the smallest bulk and tail ESS are at least 400 \citep{vehtari2021}.

\begin{table}[h!]
\centering
\caption{Settings of the simulation study.}\label{tab:simset}
\begin{tabular}{lll}
\toprule
Symbol & Quantity & Value\\
\midrule
\multicolumn{3}{l}{\textit{Population}}\\
$n$ & Number of patches & 20\\
 & Patch locations & Uniform on $[0,100]^2$\\
$\Ntot$ & Total population & 4{,}000{,}000\\
$N_i$ & Patch size & Proportional to log-normal draws\\
 & & (log-scale SD 0.6), rescaled to $\Ntot$\\
\addlinespace
\multicolumn{3}{l}{\textit{Epidemic}}\\
 & Initial infectious & 300 in the largest patch\\
$T$ & Length of epidemic & 60 days\\
$\gamma$ & Infectious period & 3 days\\
$\alpha_0$ & Within-patch transmission & 0.7\\
$\alpha_1$ & Between-patch transmission & 0.2\\
$\beta$ & Distance decay & 1.5\\
\addlinespace
\multicolumn{3}{l}{\textit{Behavioural change}}\\
$\eta$ & Weight on local information & 0.2, 0.5, 0.8\\
$\DT$ & Three-day decay level & 0.2, 0.5\\
$A^*$ & Peak population-weighted alarm level & 0.2, 0.5\\
$\lambda_{\mathrm{P}}$, $\lambda_{\mathrm{E}}$, $\kappa$ & Memory and alarm parameters & Table~\ref{tab:simcal}\\
\addlinespace
\multicolumn{3}{l}{\textit{Inference}}\\
 & Prior for $\alpha_0$, $\alpha_1$, $\beta$, $\kappa$, $\lambda_{\mathrm{P}}$, $\lambda_{\mathrm{E}}$ & $\Gam(1,1)$\\
 & Prior for $\eta$ & $\Beta(1,1)$\\
 & Chains & 4\\
 & Iterations per chain & 50{,}000\\
 & Burn-in & 10{,}000\\
 & Thinning & 10\\
\addlinespace
\multicolumn{3}{l}{\textit{Replication}}\\
 & Scenarios & 30\\
 & Epidemics per scenario & 100\\
\bottomrule
\end{tabular}
\end{table}

\begin{table}[h!]
\centering
\caption{Memory and alarm parameters in the simulation study. $\lambda_{\mathrm{P}}$ and $\lambda_{\mathrm{E}}$ are set from the three-day decay level $\DT$, and $\kappa$ is calibrated so that the peak population-weighted alarm level equals $A^*$ at $\eta=0.5$.}\label{tab:simcal}
\begin{tabular}{lcccc}
\toprule
Memory mechanism & $\DT$ & $\lambda_{\mathrm{P}}$ or $\lambda_{\mathrm{E}}$ & $\kappa$ at $A^*=0.2$ & $\kappa$ at $A^*=0.5$\\
\midrule
Memoryless  & 0    &       & 0.176 & 0.00536\\
Power-law   & 0.5  & 0.631 & 0.924 & 0.0987\\
Power-law   & 0.2  & 1.465 & 0.370 & 0.0149\\
Exponential & 0.5  & 0.347 & 0.590 & 0.0219\\
Exponential & 0.2  & 0.805 & 0.321 & 0.00967\\
\bottomrule
\end{tabular}
\end{table}

\subsection{Parameter recovery}\label{sec:simresults}

Of the 3{,}000 MCMC analyses, 2{,}999 met the convergence criterion, and the median of the smallest bulk ESS per analysis was 6{,}725. The analysis that did not converge came from the scenario with the power-law memory, $\DT=0.5$, $A^*=0.5$ and $\eta=0.8$.

\begin{figure}[h!]
\centering
\includegraphics[width=\textwidth]{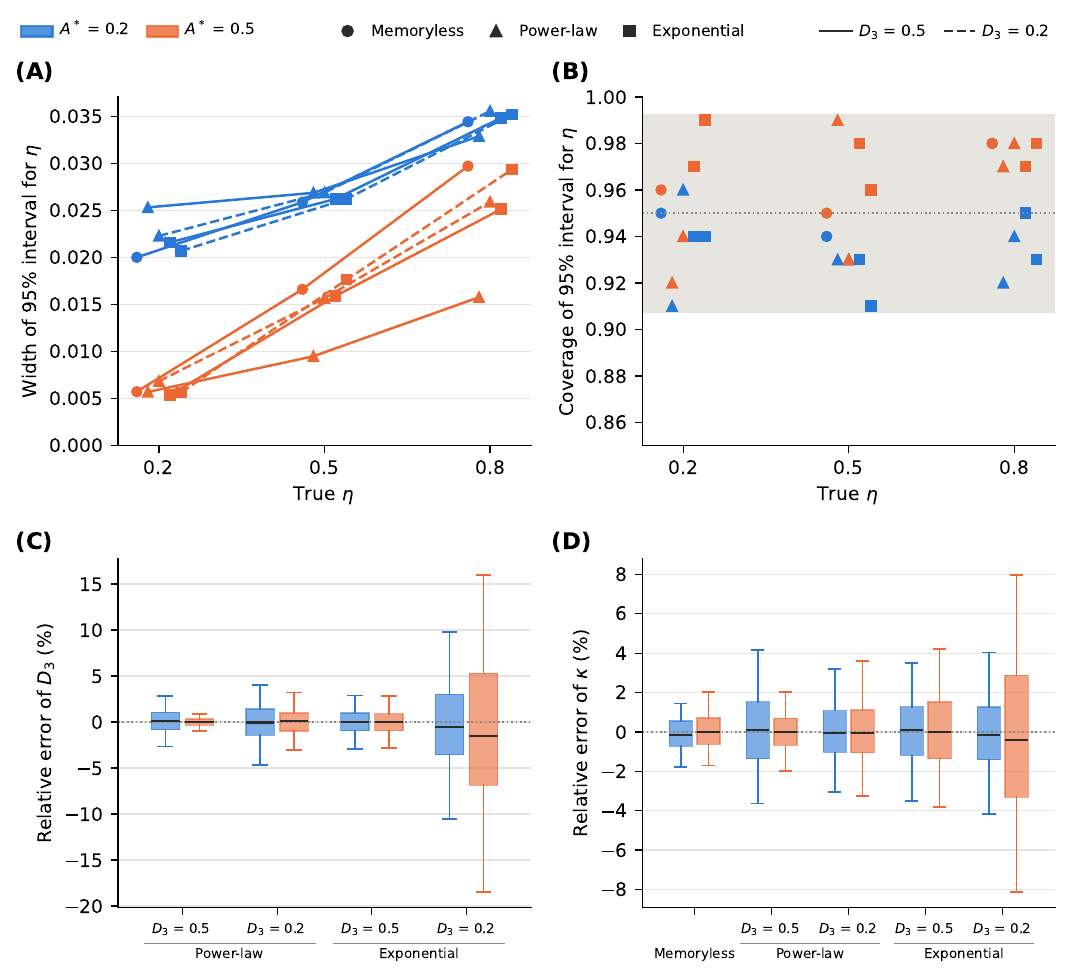}
\caption{Recovery of the parameters in the simulation study. (A) Mean width of the 95\% credible interval for $\eta$ over 100 MCMC analyses, by true $\eta$. (B) Empirical coverage of the 95\% credible interval for $\eta$. The dotted line marks the nominal level 0.95 and the grey band marks $0.95\pm1.96\{0.95(1-0.95)/100\}^{1/2}$. (C) Relative error of the posterior mean of $\DT$, computed from the posterior draws of $\lambda_{\mathrm{P}}$ or $\lambda_{\mathrm{E}}$. (D) Relative error of the posterior mean of $\kappa$. In C and D each box summarises 300 MCMC analyses pooled over the three values of $\eta$, boxes span the interquartile range and whiskers the 2.5\% and 97.5\% quantiles. Colour indicates $A^*$, marker shape indicates the memory mechanism and line type indicates $\DT$. The memoryless mechanism is drawn with solid lines. Points in A and B are offset horizontally for readability.}\label{fig:simrecovery}
\end{figure}

Figure~\ref{fig:simrecovery} summarises the recovery of the behavioural parameters, and Supplementary Tables~S10 and S11 give the values for every scenario. The weight $\eta$ is recovered with high precision in all scenarios. Its RMSE is at most 0.010, and the coverage of the 95\% credible interval stays within the grey band in Figure~\ref{fig:simrecovery}B. This band, $0.95\pm1.96\{0.95(1-0.95)/100\}^{1/2}$, is the range in which the coverage over 100 MCMC analyses falls with probability of approximately 0.95 when the true coverage is 0.95. The width of the interval roughly doubles from $\eta=0.2$ to $\eta=0.8$, and it is about twice as large at $A^*=0.2$ as at $A^*=0.5$ (Figure~\ref{fig:simrecovery}A). The memory setting has a smaller effect on this width. At $\eta=0.5$, the width ranges from 0.026 to 0.027 across the five memory settings at $A^*=0.2$, and from 0.010 to 0.018 at $A^*=0.5$ (Figure~\ref{fig:simrecovery}A). The alarm strength therefore affects the precision of $\eta$ more than the memory setting does.

Figures~\ref{fig:simrecovery}C and \ref{fig:simrecovery}D show the relative errors of $\DT$ and $\kappa$, pooled over the three values of $\eta$, and Supplementary Figure~S6 shows them for each value of $\eta$ separately. The errors are centred at zero in all settings, and the coverage of the 95\% credible interval lies between 0.93 and 0.98 for both parameters. In most settings the central 95\% of relative errors lies within 5\% of the true value. The exception is for exponential memory with $\DT=0.2$, where this range extends to 11\% at $A^*=0.2$, 19\% at $A^*=0.5$ for $\DT$, and to 8\% at $A^*=0.5$ for $\kappa$.

The transmission parameters are also recovered, with coverage between 0.92 and 0.97 (Supplementary Table~S12). Their relative RMSE is below 5\% for $\alpha_0$ and $\beta$ and between 7\% and 18\% for $\alpha_1$, with the larger values at $A^*=0.5$, where the epidemic is smallest (Figure~\ref{fig:simsetup}C). In these settings most infections come from within-patch transmission, which is why $\alpha_1$ is estimated less precisely than $\alpha_0$. Supplementary Section~S2 varies $\alpha_0$, $\alpha_1$ and $\beta$ so that between-patch transmission accounts for a larger share of infections. As this share rises, the relative RMSE of $\alpha_1$ decreases and that of $\alpha_0$ increases, so that each transmission parameter is estimated most precisely when its route carries most of the infections.

Overall, all parameters of our BC metapopulation model are recovered accurately.
The weight $\eta$ is estimated most precisely when the alarm strength is high, and $\DT$ and $\kappa$ posterior estimates are least precise under short (fast-decaying) exponential memory.
These results also hold when each simulated epidemic uses a different layout, with 95\% credible intervals for $\eta$ about 18\% wider on average (Supplementary Section~S1).

\subsection{Model misspecification and selection}\label{sec:misspec}

In practice the behavioural process behind the data is usually unknown, and so may be misspecified in the model being fitted. 
Here, we examine whether the WAIC can be used to select the model that generated the data, but also how fitting a misspecified model affects prediction.  
We take each of $\Mzero$, $\Mml$, $\Mpl$ and $\Mex$ in turn as the generating model, simulate 100 epidemics from each and fit all four models to every epidemic. Here, the generating models use $\eta=0.5$, $A^*=0.5$ and, for $\Mpl$ and $\Mex$, $\DT=0.5$, and all other settings are as in Section~\ref{sec:simsetup}.  
The MCMC analyses of the three behavioural models fitted to the data they generated are those of Section~\ref{sec:simresults}.

We compare the four models fitted to the same epidemic by the WAIC and by posterior predictive checks. 
All comparisons use converged MCMC chains only. The WAIC is computed from 1{,}000 equally spaced draws of the 16{,}000 retained draws from each MCMC analysis. 
We report the WAIC difference between each fitted model and the true generating model, averaged over the epidemics under which both converged. 
We also report the WAIC selection rate of each model, defined as the proportion of epidemics under which it produced the lowest WAIC.

Posterior predictive checks show how well each fitted model reproduces the observed epidemic. For each MCMC analysis we simulate one epidemic from each of 500 randomly selected MCMC draws and score the simulated daily new infections in each patch against the observed ones with the WIS of Eq.~\eqref{eq:wis}. We average the WIS over time and patches.
Because the WIS grows with the size of the epidemic, we divide this average by the corresponding average for the generating model on the same epidemic. 
We call the ratio the relative WIS and average it over the epidemics under which both sets of MCMC chains converged.
When fewer than half of the replicates under the generating model resulted in MCMC convergence for the fitted model, we report neither the WAIC difference nor the posterior predictive summaries of that combination. 

MCMC convergence depends on the combination of generating and fitted model (Supplementary Table~S13). 
MCMC convergence was achieved in all analyses in which the fitted model was the generating model, and in 78\% to 92\% of the analyses in which the baseline model was fitted to data generated by a model with behavioural change. 
The power-law and exponential models fitted to data generated by the memoryless model converged in only 12\% and 2\% of the simulated epidemics, respectively.  
Under the memoryless model, the memory weights are zero beyond the first lag, and any large value of $\lambda_{\mathrm{P}}$ or $\lambda_{\mathrm{E}}$ reproduces these weights almost equally well. These data therefore contain little information about $\lambda_{\mathrm{P}}$ and $\lambda_{\mathrm{E}}$, and their chains mix slowly.

\begin{figure}[p]
\centering
\includegraphics[width=\textwidth,height=0.8\textheight,keepaspectratio]{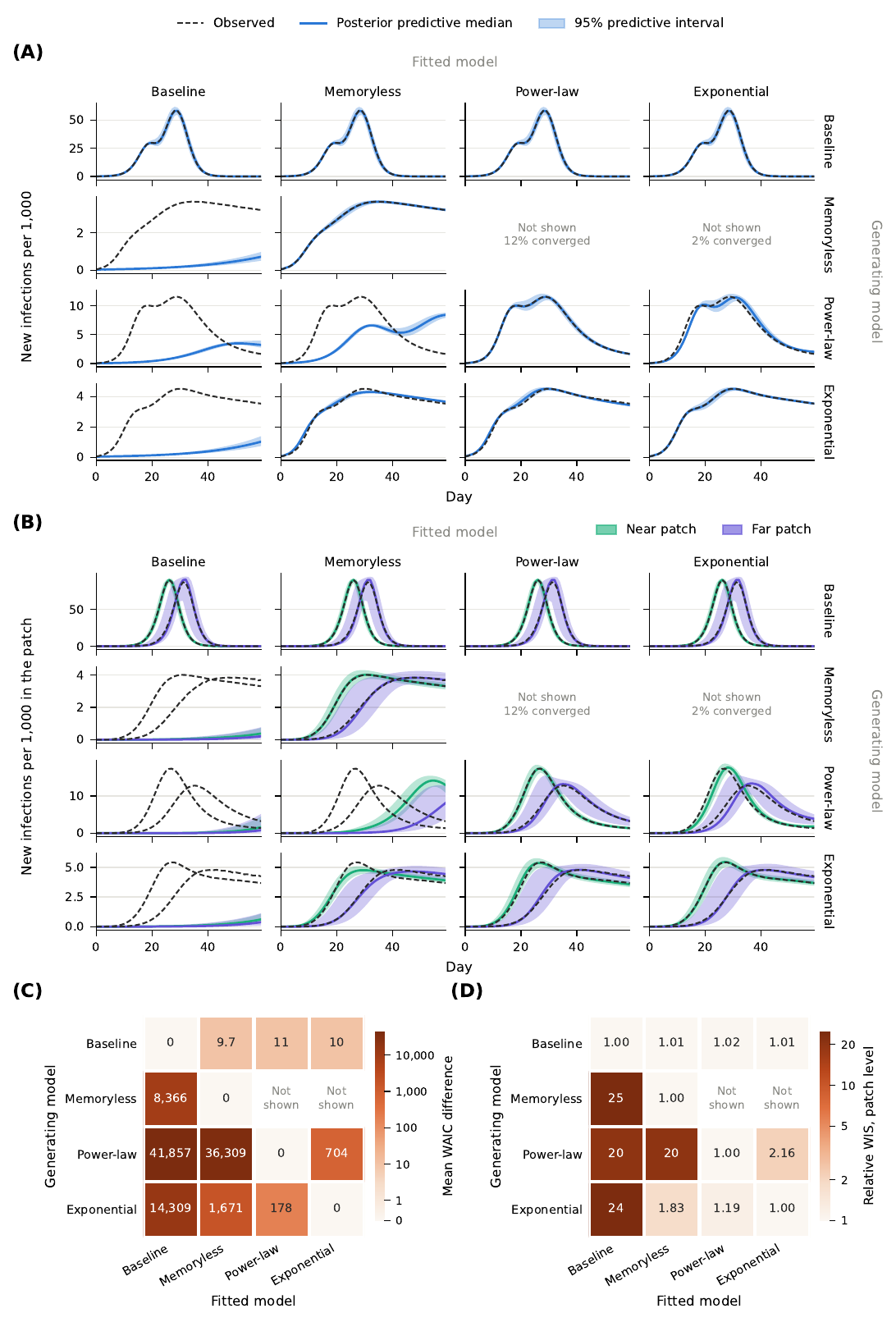}
\caption{Model misspecification and selection. In every panel, rows are the generating models and columns the fitted models. (A) Posterior predictive checks of daily new infections per 1{,}000 individuals in the whole population. Dashed lines are the observed curves averaged over the 100 epidemics. Solid lines and bands are the median and central 95\% interval of the epidemics simulated from the posterior of the fitted model, averaged over the converged MCMC analyses. (B) Posterior predictive checks of daily new infections per 1{,}000 individuals in the near and far patches of Figure~\ref{fig:simsetup}A, drawn as in A. (C) Mean WAIC of the fitted model minus WAIC of the generating model. (D) Mean relative WIS at the patch level, defined as the WIS of the posterior predictive distribution of the fitted model divided by that of the generating model on the same epidemic. Combinations in which fewer than half of the MCMC chains converged are marked as not shown.}\label{fig:misspec}
\end{figure}

The generating model has the lowest WAIC in 98\% to 100\% of the epidemics (Supplementary Table~S13), and the average WAIC differences in Figure~\ref{fig:misspec}C show how far the other models fall behind.  
When a behavioural model is fitted to data generated by the baseline model, its WAIC exceeds that of the baseline model by only about 10 on average. When the baseline model is fitted to data generated by a model with behavioural change, the average difference is much larger, at 8{,}366, 41{,}857 and 14{,}309 when the data are generated by the memoryless, power-law and exponential models, respectively. The memoryless model also fits data generated by the models with memory poorly, with average differences of 36{,}309 when the power-law model generated the data and 1{,}671 when the exponential model did. The differences between the two memory mechanisms are much smaller, at 704 when the exponential model is fitted to data generated by the power-law model and 178 when the power-law model is fitted to data generated by the exponential model.

The posterior predictive checks in Figures~\ref{fig:misspec}A and \ref{fig:misspec}B show which parts of the epidemic curve each misspecified model fails to reproduce, and Supplementary Table~S14 gives the WIS and the coverage of the 95\% predictive intervals. The baseline model reproduces none of the epidemics generated by the models with behavioural change and predicts far fewer infections, with relative WIS between 20 and 25 at the patch level (Figure~\ref{fig:misspec}D). The memoryless model fitted to data generated by the power-law model predicts an epidemic that starts late and rises again at the end of the period, with relative WIS 20. Misspecification between the two memory mechanisms has smaller effects. The exponential model fitted to data generated by the power-law model reproduces the timing of the epidemic but overstates the dip between its two peaks, with relative WIS 2.16, and the power-law model fitted to data generated by the exponential model is close to the generating model, with relative WIS 1.19. At the patch level, the models with the correct memory mechanism reproduce both the early epidemic in the near patch and the later one in the far patch (Figure~\ref{fig:misspec}B).

Overall, we found that the WAIC can be used to identify the generating model correctly in these simulations. When the data are generated by a model with behaviour change, omitting behaviour change degrades prediction most. When the data are generated by a model with memory, a memoryless alarm function degrades prediction more than a misspecified memory mechanism.

\section{Application}\label{sec:app}

In this section we apply the framework to the 2001 FMD epidemic in Cumbria, England. A national ban on livestock movements was imposed on 23 February 2001 \citep{ferguson2001}, after which the main control measure was the culling of livestock on infected premises (IPs) and on farms judged to be at risk. Throughout this paper, we say that a farm is culled to mean that its livestock are culled. In Cumbria, the delay from report to cull of IPs fell from several days in the first weeks of the epidemic to about one day or less from April onwards (Figure~\ref{fig:fmddata}C). We model this acceleration of culling as a behavioural response to reported cases and use $\eta$ to ask whether the behavioural response is driven by reports in the parish itself or by reports elsewhere in Cumbria.

\subsection{Setup}\label{sec:fmddata}\label{sec:fmdmodel}\label{sec:fmdinf}\label{sec:ppc}

\begin{figure}[h!]
\centering
\includegraphics[width=\textwidth]{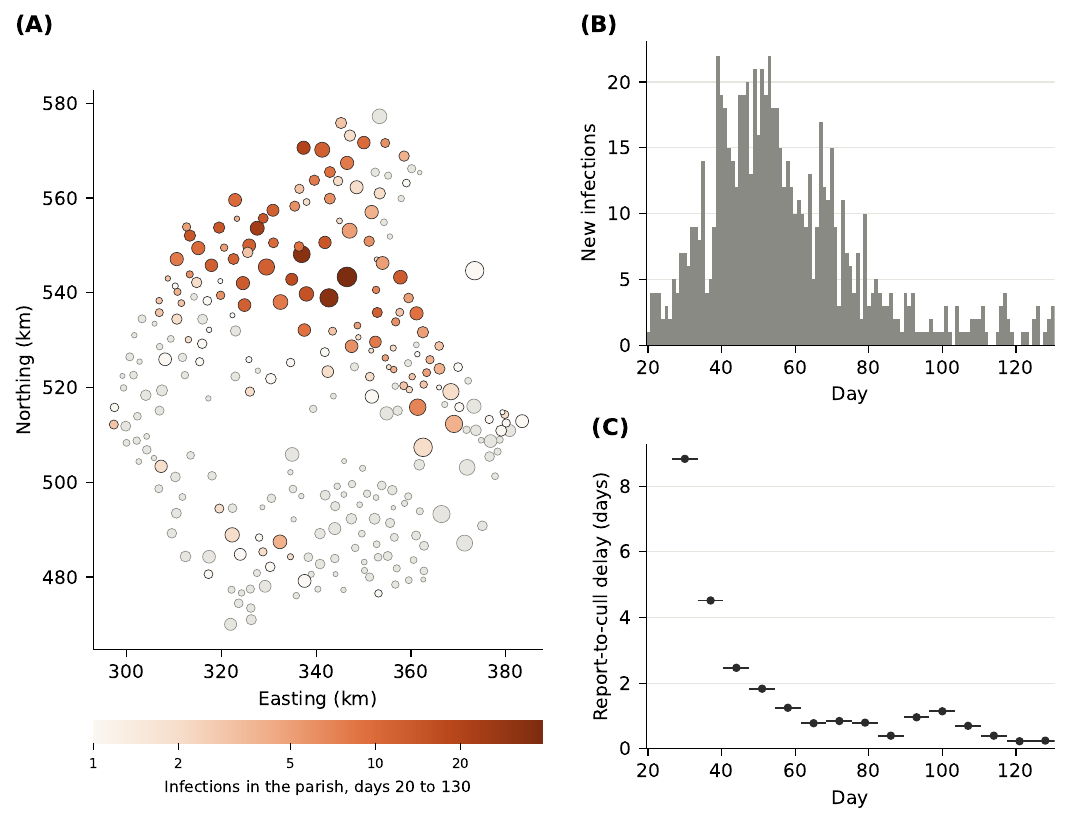}
\caption{Data in the Cumbria application. (A) Locations of the 267 parishes, with marker area proportional to the number of farms. Colour shows the number of IP infections in the parish over days 20 to 130, and grey marks parishes without such infections. (B) Daily number of new IP infections. (C) Weekly report-to-cull delay of IPs, defined in Section~\ref{sec:ppc}. Each point is one week and its horizontal bar spans the days of that week. Weeks without culls are omitted. Day 0 is 1 February 2001.}\label{fig:fmddata}
\end{figure}

The data contain the location of each farm in Cumbria, the infection, report and cull dates of each IP, and the cull date of each farm culled pre-emptively as a contiguous premises or dangerous contact (CP/DC). We take each parish as a patch and remove parishes with fewer than five farms. This leaves $n=267$ parishes and 5{,}757 farms (Figure~\ref{fig:fmddata}A). Patch size $N_i$ is the number of farms in parish $i$ (median 17, range 5 to 88), the location of a parish is the mean of its farm coordinates, and $d_{ij}$ is the distance between parish locations in kilometres. Day 0 is 1 February 2001. The first infection of a Cumbrian IP is on day 20, and we analyse days 20 to 130 (21 February to 11 June 2001), which contain 742 IP infections (Figure~\ref{fig:fmddata}B).

We use a susceptible-exposed-infectious-removed (SEIR) framework. An IP is exposed for five days after infection and then infectious until the day before it is culled. A farm is susceptible until it is infected or, for CP/DC farms, until its cull date. Let $E_i(t)$ be the number of farms in parish $i$ infected on day $t$, $S_i(t)$ the number of susceptible farms and $I_i(t)$ the number of infectious IPs. Transmission follows Eq.~\eqref{eq:ilm} with a spark term $\epsilon$ for infections from outside the modelled population,
\begin{equation}\label{eq:fmdtrans}
E_i(t)\mid\mathcal{H}(t)\sim\Bin\Bigl(S_i(t),\,1-\exp\Bigl\{-\Bigl[\epsilon+\alpha_0\frac{I_i(t)}{N_i}+\alpha_1\sum_{j\neq i}d_{ij}^{-\beta}\frac{I_j(t)}{N_j}\Bigr]\Bigr\}\Bigr).
\end{equation}

The behavioural response is assumed to affect the culling rate. Let $Q_i(t)$ be the number of IPs in parish $i$ that have been reported by day $t$ and not culled before day $t$, and $K_i(t)$ the number of these IPs culled on day $t$. Each of these $Q_i(t)$ IPs is culled on day $t$ with probability $q_i(t)$,
\begin{equation}\label{eq:cull}
K_i(t)\mid\mathcal{H}(t)\sim\Bin\bigl(Q_i(t),\,q_i(t)\bigr),\qquad q_i(t)=1-(1-q_0)\{1-A_i(t)\},
\end{equation}
where $q_0=1-e^{-c_0}$ is the daily cull probability without the alarm function. A higher alarm level raises the daily cull probability above $q_0$ and shortens the delay from report to cull. The alarm function follows Eq.~\eqref{eq:bc-metapop}, so that $q_i(t)=1-\exp\{-c_0-\psi_i(t)/\kappa\}$. The signal $\psi_i(t)$ follows Eq.~\eqref{eq:signal} with new infections replaced by new reports, which are the information available to farmers and authorities. The count $Y_i(s)$ in Eq.~\eqref{eq:signal} becomes the number $r_i(s)$ of IPs in parish $i$ reported on day $s$, $Y(s)$ becomes $R(s)=\sum_i r_i(s)$ over the 267 parishes, and reports from day 0 onwards enter the sum.

As in Section~\ref{sec:sim}, we combine the exponential alarm function with the three memory mechanisms of Section~\ref{sec:bcilm} and add a baseline model with $q_i(t)=q_0$. These are the culling versions of $\Mzero$, $\Mml$, $\Mpl$ and $\Mex$. To test the spatial structure of the risk signal directly, we also fit $\Mpl$ and $\Mex$ with $\eta$ fixed at 0, so that culling responds only to reports in other parishes, and with $\eta$ fixed at 1, so that culling responds only to reports in the parish itself. We also apply other forms of the alarm function to these data, and the results are given in Supplementary Section~S3.

The likelihood is the product of a transmission likelihood and a culling likelihood. The transmission likelihood covers all parishes over days 21 to 130 and conditions on the infections observed on day 20. The culling likelihood covers all parishes over days 20 to 130. The first depends only on $(\epsilon,\alpha_0,\alpha_1,\beta)$ and the second only on the culling parameters, so with independent priors the posterior factorises in the same way. We therefore fit the transmission model once and each culling model separately. Since all culling models share the transmission component, we compare them by the WAIC of the culling likelihood, whose observation units are the parish-days $(i,t)$ with $Q_i(t)>0$.

The parameters $\epsilon$, $\alpha_0$, $\alpha_1$, $\beta$, $c_0$, $\kappa$, $\lambda_{\mathrm{P}}$ and $\lambda_{\mathrm{E}}$ have $\Gam(1,1)$ priors and $\eta$ has a $\Beta(1,1)$ prior, as in Section~\ref{sec:simsetup}. For each model we run four chains of 100{,}000 iterations, discard the first 20{,}000 as burn-in and thin by 20, which leaves 16{,}000 posterior draws, and we use the convergence criterion of Section~\ref{sec:simsetup}.

We assess the fitted models with posterior predictive checks. For each model we simulate 500 epidemics forward from day 20, each from a joint posterior draw of the transmission and culling parameters. Each simulation starts from the infections observed on day 20 and removes CP/DC farms from the susceptible pool on their observed cull dates. A newly infected farm becomes infectious five days after infection and is reported seven days after infection, which is the mode of the observed infection-to-report interval. After its report the farm is culled with daily probability $q_i(t)$, with the alarm level computed from the simulated reports, and it stays infectious until it is culled.

We compare the simulations with two observed series. The first is the daily number of new infections over days 20 to 130, for which we compute the WIS of Eq.~\eqref{eq:wis} averaged over time and compare the predicted and observed total numbers of infections. The second is the weekly report-to-cull delay, defined as the number of farm-days spent waiting for cull in a week divided by the number of culls in that week, $\sum\{Q_i(t)-K_i(t)\}/\sum K_i(t)$ with sums over parishes and the days of the week, and computed for each week with at least one cull.

\subsection{Results}\label{sec:fmdresults}

All MCMC analyses meet the convergence criterion, with largest $\Rhat$ of 1.002 and smallest bulk and tail ESS of 2{,}848 and 1{,}243, and Table~\ref{tab:fmd} gives the posterior summaries.

\begin{table}[t]
\centering
\caption{Posterior medians and equal-tailed 95\% credible intervals (in brackets) in the Cumbria application. The transmission parameters are shared by the four culling models.}\label{tab:fmd}
\small
\setlength{\tabcolsep}{8pt}
\begin{tabular}{ccccc}
\toprule
 & $\Mzero$ & $\Mml$ & $\Mpl$ & $\Mex$\\
\midrule
\multicolumn{5}{l}{\textit{Transmission}}\\
\multirow{2}{*}{$\epsilon\times10^{4}$} & \multicolumn{4}{c}{1.39}\\
 & \multicolumn{4}{c}{(0.95, 1.91)}\\
\addlinespace[2pt]
\multirow{2}{*}{$\alpha_0$} & \multicolumn{4}{c}{0.094}\\
 & \multicolumn{4}{c}{(0.077, 0.112)}\\
\addlinespace[2pt]
\multirow{2}{*}{$\alpha_1$} & \multicolumn{4}{c}{0.220}\\
 & \multicolumn{4}{c}{(0.160, 0.294)}\\
\addlinespace[2pt]
\multirow{2}{*}{$\beta$} & \multicolumn{4}{c}{1.92}\\
 & \multicolumn{4}{c}{(1.78, 2.05)}\\
\addlinespace
\multicolumn{5}{l}{\textit{Culling}}\\
\multirow{2}{*}{$c_0$} & 0.543 & 0.419 & 0.045 & 0.085\\
 & (0.503, 0.584) & (0.369, 0.468) & (0.004, 0.111) & (0.027, 0.149)\\
\addlinespace[2pt]
\multirow{2}{*}{$\kappa$} &  & 0.116 & 0.073 & 0.125\\
 &  & (0.048, 0.188) & (0.051, 0.115) & (0.097, 0.160)\\
\addlinespace[2pt]
\multirow{2}{*}{$\lambda_{\mathrm{P}}$ or $\lambda_{\mathrm{E}}$} &  &  & 0.262 & 0.007\\
 &  &  & (0.097, 0.409) & ($<$0.001, 0.018)\\
\addlinespace[2pt]
\multirow{2}{*}{$\eta$} &  & 0.759 & 0.166 & 0.164\\
 &  & (0.310, 0.988) & (0.107, 0.235) & (0.101, 0.238)\\
\bottomrule
\end{tabular}
\end{table}

\begin{figure}[p]
\centering
\includegraphics[width=\textwidth,height=0.8\textheight,keepaspectratio]{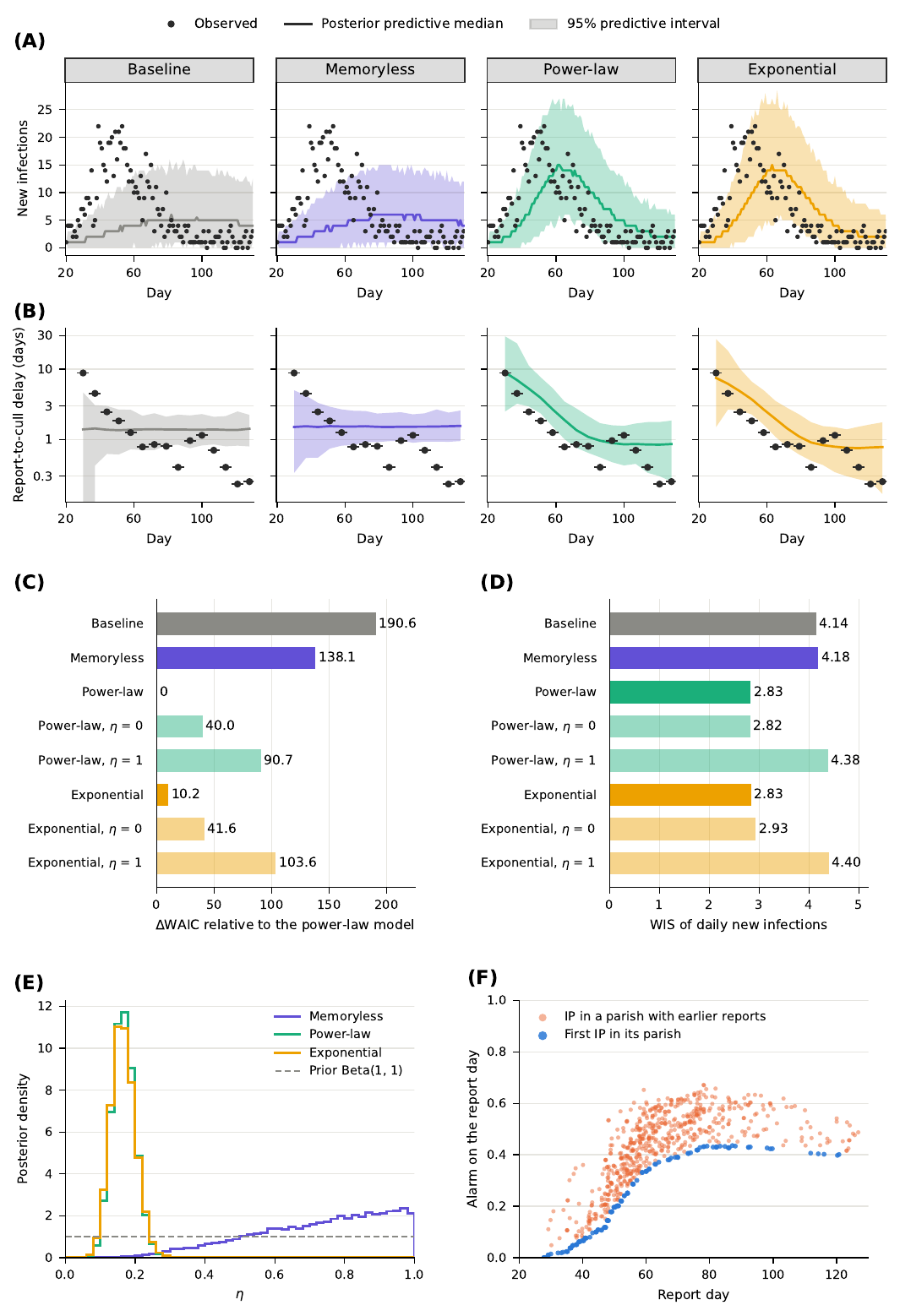}
\caption{Posterior predictive checks, model comparison and the estimated alarm level in the Cumbria application. (A) Daily new infections in Cumbria. (B) Weekly report-to-cull delay of IPs on a log scale, with weeks drawn as in Figure~\ref{fig:fmddata}C. In A and B the columns are the fitted models, points are the observed values, and lines and bands are the medians and central 95\% intervals of 500 epidemics simulated from the posterior. (C) WAIC of each model minus that of $\Mpl$. (D) WIS of the posterior predictive distribution of daily new infections in Cumbria, averaged over time. (E) Posterior densities of $\eta$, with the $\Beta(1,1)$ prior as a dashed line. (F) Posterior median of the alarm level under $\Mpl$ on the report day of each IP, for IPs that are the first in their parish and for IPs in parishes with earlier reports. Points are jittered horizontally.}\label{fig:fmdppc}
\end{figure}

Models with memory reproduce the epidemic better (Figure~\ref{fig:fmdppc}). The two models with memory have the lowest WAIC and WIS, and the memoryless and baseline models fall well behind them. Without memory the predicted delay from report to cull stays flat, so culling is too fast early in the epidemic and too slow later, and the predicted epidemic neither reaches the observed peak nor turns over. With power-law or exponential memory the models reproduce both the decline of the delay and the rise and fall of daily infections. Both still predict too few infections early in the epidemic and too many late in it.

Under $\Mpl$ and $\Mex$ the estimated $c_0$ is much smaller than under $\Mzero$ (Table~\ref{tab:fmd}). Under these models, IPs reported early in the epidemic, when the alarm level is still low, are culled slowly, and the later fall in the delay from report to cull is represented by the rise of the alarm level as reports accumulate. The memory is long. The posterior median of 14-day decay level $D_{14}$ is 0.50 (95\% CI 0.34 to 0.77) under power-law memory and 0.91 (0.80 to 0.99) under exponential memory, so reports from two weeks earlier still carry about half or more of the weight of the most recent reports (Supplementary Figure~S7). The alarm function responds mainly to reports elsewhere in Cumbria. Under both memory mechanisms the posterior of $\eta$ concentrates around 0.17, while under the memoryless model it stays wide (Figure~\ref{fig:fmdppc}E). Fixing $\eta$ shows that the alarm function needs both sources of information (Figure~\ref{fig:fmdppc}C). Removing local information ($\eta=0$) increases the WAIC, and removing external information ($\eta=1$) increases it more than twice as much and degrades the predictions of daily infections (Figure~\ref{fig:fmdppc}D). 

Figure~\ref{fig:fmdppc}F shows the alarm level that each IP meets on the day it is reported. An IP that is the first in its parish has no earlier local reports, so its alarm level comes entirely from reports elsewhere, and these IPs trace the part of the alarm level that all parishes share. IPs in parishes with earlier reports lie above them, and the vertical gap between the two groups reflects the contribution of local reports. This gap stays about the same size throughout the epidemic, while the shared part rises from near zero to a plateau as reports accumulate across Cumbria. Local reports therefore drive the alarm level early in the epidemic, when IPs are concentrated in a few parishes, and reports elsewhere drive it once the epidemic has spread.

Overall, the acceleration of culling in Cumbria is best described by an alarm function with a long memory that combines reports in the parish itself and reports elsewhere. Two problems remain under this model. As noted above, $\Mpl$ predicts too few infections early in the epidemic and too many later, and it also misses the further fall of the delay from mid-May (Figure~\ref{fig:fmdppc}A and B). In Supplementary Section~S4 we extend $\Mpl$ with a spark term that decays from an initial pulse and with a step increase in the culling hazard from mid-May. The first removes most of the timing error and the second reproduces the late delays. 
The estimate of $\eta$ changes little under either extension.

\section{Discussion}\label{sec:disc}

In this paper, we have extended behavioural change ILMs to a metapopulation by giving each patch an alarm function driven by a weighted mix of local and external information, so that the spatial source of a behavioural response can be estimated from outbreak data. In the simulations the spatial weight was recovered together with the strength and memory of the behavioural response, and the generating model had the lowest WAIC in almost all simulated epidemics.
In the Cumbria FMD case study, culling responded mainly to reports across the county, with a long memory and a smaller contribution from reports in the same parish.

The spatial weight is identified from the timing of the behavioural response across patches. A local behavioural response rises in each patch as the epidemic arrives there, whereas an external behavioural response rises everywhere at once. A high alarm level makes this difference more visible in incidence, which is consistent with alarm strength mattering more than memory length for the precision of the spatial weight. It also suggests that estimating the spatial weight requires data resolved by patch and in time, from an epidemic that reaches different patches at different times.

Memory shaped both the fit and the estimate of the spatial weight. In the simulations, when the data were generated by a model with memory, a memoryless alarm function cost more than the wrong memory mechanism, and in data generated by the memoryless model the decay parameter was weakly informed and mixed slowly. In the FMD application, the memoryless model left the spatial weight poorly determined, whereas power-law and exponential memory gave almost the same estimate, and the form of the alarm function mattered even less (Supplementary Section~S3). In our analyses, whether to include memory was therefore a more consequential choice than the memory mechanism. Once memory was included, the spatial weight showed that culling responded to both sources of information. Reports in the same parish contributed mainly in the first weeks, when reports were concentrated in a few parishes, and fixing the behavioural response to be purely local or purely external worsened the fit. Assumptions about how a behavioural response is triggered can therefore be checked against outbreak data.

The alarm function describes an association between recent reports and the speed of culling, and part of the change in culling is not explained by reports. The observed delay kept falling from mid-May while the predicted delay levelled off, and the estimate of the spatial weight changed little when a step in the culling hazard was added to the model (Supplementary Section~S4).

The framework can be extended in several directions. The alarm function in this paper is driven by one type of epidemic information, and its form and memory are the same in every patch. Behavioural responses may also depend on other information, such as deaths (e.g. in human disease) or media coverage. The risk signal could be extended to several sources, each with its own weight on local information, building on population-level models in which the relative contributions of cases and deaths to the alarm function are estimated \citep{ward2026multivariable}. Patches could also differ in their behavioural response, with their own alarm or memory parameters under a hierarchical prior or a weight on local information that varies between patches, and covariates such as herd size or farm type could enter the alarm function as well as the transmission model.

We fixed the infectious period in the simulations and the latent period in the application, which together with the observed event times gives a likelihood that can be evaluated directly. In many outbreaks infection and removal times are not observed, and the latent and infectious periods are themselves of interest. These periods can be estimated by data-augmented MCMC \citep{malik2016,pokharel2022}, but the number of such unknowns grows with the number of individuals and each iteration becomes more expensive. Several approaches have been developed to reduce this cost for spatial ILMs. Sampling-based approximations compute the infectious pressure from a subset of the infectious individuals \citep{malik2016}, and aggregation and composite methods fit the model to clustered data or to subpopulations that interact little \citep{deeth2016,ward2022efficient,zhang2026composite}. Likelihood-free methods, which work with simulated epidemics in place of the likelihood, offer a further option, including approximate Bayesian computation \citep{mckinley2014,almutiry2020}, Gaussian process emulation \citep{pokharel2016gaussian,pokharel2022}, and neural posterior estimation \citep{mao2026npe}. These approaches could allow the latent and infectious periods to be estimated together with the behavioural parameters, and the framework to be applied to larger populations.

\section*{Acknowledgements}
This research was supported by the Natural Sciences and Engineering
Research Council of Canada (NSERC) Discovery Grant 
(RGPIN/03292-2022) of R.D.
Y.M. was supported by a  Pacific Institute for the Mathematical Sciences (PIMS) Postdoctoral Fellowship.
The funders had no role in study design, data collection and analysis, decision to publish, or preparation of the manuscript.
\section*{Data and Code Availability}
The code used in this study is available at \url{https://github.com/YichengMao98/BC-Metapopulation}.

\bibliographystyle{apalike}
\bibliography{refs}

\begin{thebibliography}{}

\bibitem[Almutiry and Deardon, 2020]{almutiry2020}
Almutiry, W. and Deardon, R. (2020).
\newblock Incorporating contact network uncertainty in individual level models
  of infectious disease using approximate {B}ayesian computation.
\newblock {\em The International Journal of Biostatistics}, 16(1):20170092.

\bibitem[Andrieu and Thoms, 2008]{andrieu2008}
Andrieu, C. and Thoms, J. (2008).
\newblock A tutorial on adaptive {MCMC}.
\newblock {\em Statistics and Computing}, 18(4):343--373.

\bibitem[Bauch and Galvani, 2013]{bauch2013}
Bauch, C.~T. and Galvani, A.~P. (2013).
\newblock Social factors in epidemiology.
\newblock {\em Science}, 342(6154):47--49.

\bibitem[Bracher et~al., 2021]{bracher2021}
Bracher, J., Ray, E.~L., Gneiting, T., and Reich, N.~G. (2021).
\newblock Evaluating epidemic forecasts in an interval format.
\newblock {\em PLoS Computational Biology}, 17(2):e1008618.

\bibitem[Deardon et~al., 2010]{deardon2010}
Deardon, R., Brooks, S.~P., Grenfell, B.~T., Keeling, M.~J., Tildesley, M.~J.,
  Savill, N.~J., Shaw, D.~J., and Woolhouse, M. E.~J. (2010).
\newblock Inference for individual-level models of infectious diseases in large
  populations.
\newblock {\em Statistica Sinica}, 20(1):239--261.

\bibitem[Deeth and Deardon, 2016]{deeth2016}
Deeth, L.~E. and Deardon, R. (2016).
\newblock Spatial data aggregation for spatio-temporal individual-level models
  of infectious disease transmission.
\newblock {\em Spatial and Spatio-temporal Epidemiology}, 17:95--104.

\bibitem[d'Onofrio and Manfredi, 2009]{donofrio2009}
d'Onofrio, A. and Manfredi, P. (2009).
\newblock Information-related changes in contact patterns may trigger
  oscillations in the endemic prevalence of infectious diseases.
\newblock {\em Journal of Theoretical Biology}, 256(3):473--478.

\bibitem[Eksin et~al., 2019]{eksin2019}
Eksin, C., Paarporn, K., and Weitz, J.~S. (2019).
\newblock Systematic biases in disease forecasting: The role of behavior
  change.
\newblock {\em Epidemics}, 27:96--105.

\bibitem[Ferguson et~al., 2001]{ferguson2001}
Ferguson, N.~M., Donnelly, C.~A., and Anderson, R.~M. (2001).
\newblock The foot-and-mouth epidemic in great britain: Pattern of spread and
  impact of interventions.
\newblock {\em Science}, 292(5519):1155--1160.

\bibitem[Funk et~al., 2009]{funk2009}
Funk, S., Gilad, E., Watkins, C., and Jansen, V. A.~A. (2009).
\newblock The spread of awareness and its impact on epidemic outbreaks.
\newblock {\em Proceedings of the National Academy of Sciences},
  106(16):6872--6877.

\bibitem[Funk et~al., 2010]{funk2010}
Funk, S., Salath{\'e}, M., and Jansen, V. A.~A. (2010).
\newblock Modelling the influence of human behaviour on the spread of
  infectious diseases: A review.
\newblock {\em Journal of the Royal Society Interface}, 7(50):1247--1256.

\bibitem[Gelman et~al., 2014]{gelman2014}
Gelman, A., Hwang, J., and Vehtari, A. (2014).
\newblock Understanding predictive information criteria for {B}ayesian models.
\newblock {\em Statistics and Computing}, 24(6):997--1016.

\bibitem[Grenfell and Harwood, 1997]{grenfell1997}
Grenfell, B. and Harwood, J. (1997).
\newblock (meta)population dynamics of infectious diseases.
\newblock {\em Trends in Ecology \& Evolution}, 12(10):395--399.

\bibitem[Haario et~al., 2001]{haario2001}
Haario, H., Saksman, E., and Tamminen, J. (2001).
\newblock An adaptive {M}etropolis algorithm.
\newblock {\em Bernoulli}, 7(2):223--242.

\bibitem[Keeling and Rohani, 2008]{keeling2008}
Keeling, M.~J. and Rohani, P. (2008).
\newblock {\em Modeling Infectious Diseases in Humans and Animals}.
\newblock Princeton University Press, Princeton.

\bibitem[Lam et~al., 2015]{lam2015}
Lam, S.~K., Pitrou, A., and Seibert, S. (2015).
\newblock Numba: A {LLVM}-based {P}ython {JIT} compiler.
\newblock In {\em Proceedings of the Second Workshop on the LLVM Compiler
  Infrastructure in HPC}, pages 1--6.

\bibitem[Malik et~al., 2016]{malik2016}
Malik, R., Deardon, R., and Kwong, G. P.~S. (2016).
\newblock Parameterizing spatial models of infectious disease transmission that
  incorporate infection time uncertainty using sampling-based likelihood
  approximations.
\newblock {\em PLoS ONE}, 11(1):e0146253.

\bibitem[Mao and Deardon, 2026]{mao2026npe}
Mao, Y. and Deardon, R. (2026).
\newblock Neural posterior estimation for spatial individual-level epidemic
  models.
\newblock arXiv:2605.29180.

\bibitem[Mao et~al., 2026a]{mao2026Identifying}
Mao, Y., Deardon, R., and Deeth, L.~E. (2026a).
\newblock Identifying memory mechanisms in {B}ayesian models of behavioural
  change during epidemics.
\newblock {\em Epidemics}, 56:100927.

\bibitem[Mao et~al., 2026b]{mao2026}
Mao, Y., Deardon, R., and Deeth, L.~E. (2026b).
\newblock Memory mechanisms for behavioural change in {B}ayesian
  individual-level spatial epidemic models.
\newblock {\em Infectious Disease Modelling}, 11(4):1536--1553.

\bibitem[McKinley et~al., 2014]{mckinley2014}
McKinley, T.~J., Ross, J.~V., Deardon, R., and Cook, A.~R. (2014).
\newblock Simulation-based {B}ayesian inference for epidemic models.
\newblock {\em Computational Statistics \& Data Analysis}, 71:434--447.

\bibitem[Perra et~al., 2011]{perra2011}
Perra, N., Balcan, D., Gon{\c{c}}alves, B., and Vespignani, A. (2011).
\newblock Towards a characterization of behavior-disease models.
\newblock {\em PLoS ONE}, 6(8):e23084.

\bibitem[Pokharel and Deardon, 2016]{pokharel2016gaussian}
Pokharel, G. and Deardon, R. (2016).
\newblock Gaussian process emulators for spatial individual-level models of
  infectious disease.
\newblock {\em Canadian Journal of Statistics}, 44(4):480--501.

\bibitem[Pokharel and Deardon, 2022]{pokharel2022}
Pokharel, G. and Deardon, R. (2022).
\newblock Emulation-based inference for spatial infectious disease transmission
  models incorporating event time uncertainty.
\newblock {\em Scandinavian Journal of Statistics}, 49(1):455--479.

\bibitem[Roberts et~al., 1997]{roberts1997}
Roberts, G.~O., Gelman, A., and Gilks, W.~R. (1997).
\newblock Weak convergence and optimal scaling of random walk {M}etropolis
  algorithms.
\newblock {\em The Annals of Applied Probability}, 7(1):110--120.

\bibitem[Roberts and Rosenthal, 2009]{roberts2009}
Roberts, G.~O. and Rosenthal, J.~S. (2009).
\newblock Examples of adaptive {MCMC}.
\newblock {\em Journal of Computational and Graphical Statistics},
  18(2):349--367.

\bibitem[Vehtari et~al., 2017]{vehtari2017}
Vehtari, A., Gelman, A., and Gabry, J. (2017).
\newblock Practical {B}ayesian model evaluation using leave-one-out
  cross-validation and {WAIC}.
\newblock {\em Statistics and Computing}, 27(5):1413--1432.

\bibitem[Vehtari et~al., 2021]{vehtari2021}
Vehtari, A., Gelman, A., Simpson, D., Carpenter, B., and B{\"u}rkner, P.-C.
  (2021).
\newblock Rank-normalization, folding, and localization: An improved
  {$\widehat{R}$} for assessing convergence of {MCMC}.
\newblock {\em Bayesian Analysis}, 16(2):667--718.

\bibitem[Verelst et~al., 2016]{verelst2016}
Verelst, F., Willem, L., and Beutels, P. (2016).
\newblock Behavioural change models for infectious disease transmission: A
  systematic review (2010--2015).
\newblock {\em Journal of the Royal Society Interface}, 13(125):20160820.

\bibitem[Ward et~al., 2023]{ward2023bayesian}
Ward, C., Deardon, R., and Schmidt, A.~M. (2023).
\newblock {B}ayesian modeling of dynamic behavioral change during an epidemic.
\newblock {\em Infectious Disease Modelling}, 8(4):947--963.

\bibitem[Ward et~al., 2026]{ward2026multivariable}
Ward, C., Deardon, R., and Schmidt, A.~M. (2026).
\newblock Multivariable behavioral change modeling of epidemics in the presence
  of undetected infections.
\newblock {\em Statistics in Medicine}, 45(18--19):e70709.

\bibitem[Ward et~al., 2025]{ward2025}
Ward, M.~A., Deardon, R., and Deeth, L.~E. (2025).
\newblock A framework for incorporating behavioural change into
  individual-level spatial epidemic models.
\newblock {\em Canadian Journal of Statistics}, 53(1):e11828.

\bibitem[Ward et~al., 2022]{ward2022efficient}
Ward, M.~A., Deeth, L.~E., and Deardon, R. (2022).
\newblock Computationally efficient parameter estimation for spatial
  individual-level models of infectious disease transmission.
\newblock {\em Spatial and Spatio-temporal Epidemiology}, 41:100497.

\bibitem[Watanabe, 2010]{watanabe2010}
Watanabe, S. (2010).
\newblock Asymptotic equivalence of {B}ayes cross validation and widely
  applicable information criterion in singular learning theory.
\newblock {\em Journal of Machine Learning Research}, 11:3571--3594.

\bibitem[Weitz et~al., 2020]{weitz2020}
Weitz, J.~S., Park, S.~W., Eksin, C., and Dushoff, J. (2020).
\newblock Awareness-driven behavior changes can shift the shape of epidemics
  away from peaks and toward plateaus, shoulders, and oscillations.
\newblock {\em Proceedings of the National Academy of Sciences},
  117(51):32764--32771.

\bibitem[Wu et~al., 2012]{wu2012}
Wu, Q., Fu, X., Small, M., and Xu, X.-J. (2012).
\newblock The impact of awareness on epidemic spreading in networks.
\newblock {\em Chaos}, 22(1):013101.

\bibitem[Zhang et~al., 2026]{zhang2026composite}
Zhang, Y., Deardon, R., and Deeth, L.~E. (2026).
\newblock Composite method for fast computation of individual level spatial
  epidemic models.
\newblock {\em Spatial Statistics}, 72:100957.

\end{thebibliography}

\clearpage
\appendix
\setcounter{section}{0}\setcounter{equation}{0}\setcounter{table}{0}\setcounter{figure}{0}
\renewcommand{\thesection}{S\arabic{section}}
\renewcommand{\theequation}{S\arabic{equation}}
\renewcommand{\thetable}{S\arabic{table}}
\renewcommand{\thefigure}{S\arabic{figure}}
\begin{center}{\LARGE Supplementary Material}\end{center}
\addcontentsline{toc}{section}{Supplementary Material}

\section{Recovery with a different layout for each epidemic}\label{si:layout}

In the main text all simulated epidemics share one layout of patch locations and sizes (Figure~2A of the main text). Here we repeat the recovery study of Section~3.2 of the main text with a different layout for each simulated epidemic. For each replicate, we draw the patch coordinates and the patch sizes as in Section~3.1 of the main text with new random seeds, and all other settings are those of the main text. 

Of the 3{,}000 MCMC analyses, 2{,}999 met the convergence criterion, and the median of the smallest bulk ESS per analysis was 6{,}714. The analysis that did not converge came from the scenario with exponential memory, $\DT=0.2$, $A^*=0.5$ and $\eta=0.2$.

\begin{figure}[h!]
\centering
\includegraphics[width=\textwidth]{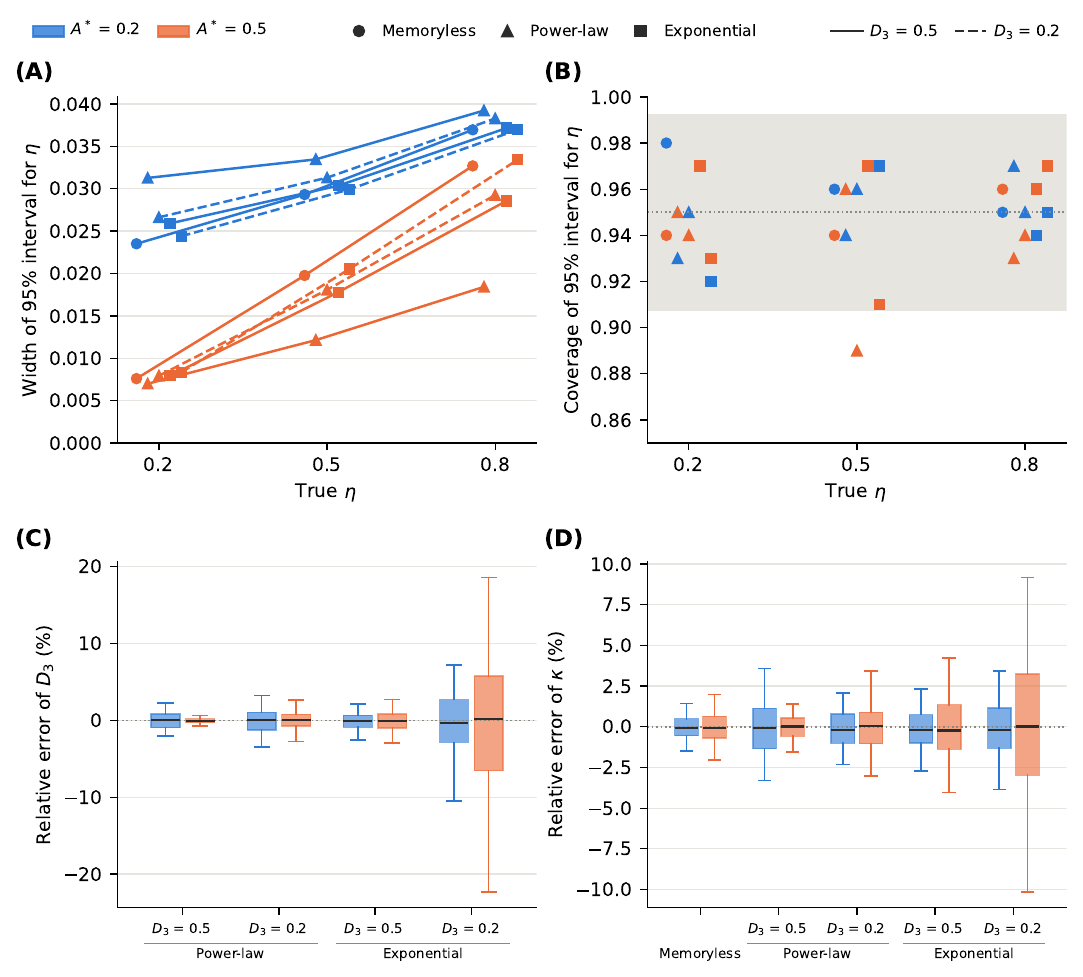}
\caption{Recovery of the parameters with a different layout for each simulated epidemic, drawn as in Figure~3 of the main text. (A) Mean width of the 95\% credible interval for $\eta$ over 100 MCMC analyses, by true $\eta$. (B) Empirical coverage of the 95\% credible interval for $\eta$. The dotted line marks the nominal level 0.95 and the grey band marks $0.95\pm1.96\{0.95(1-0.95)/100\}^{1/2}$. (C) Relative error of the posterior mean of $\DT$. (D) Relative error of the posterior mean of $\kappa$. In C and D each box summarises 300 MCMC analyses pooled over the three values of $\eta$, boxes span the interquartile range and whiskers the 2.5\% and 97.5\% quantiles. Colour indicates $A^*$, marker shape indicates the memory mechanism and line type indicates $\DT$. Points in A and B are offset horizontally for readability.}\label{fig:si_layout}
\end{figure}

Figure~\ref{fig:si_layout} repeats Figure~3 of the main text with random layouts, and Table~\ref{tab:si_layout} gives the recovery of all parameters. The conclusions of Section~3.2 of the main text hold. The weight $\eta$ is recovered with RMSE at most 0.010, and the coverage of its 95\% credible interval lies between 0.89 and 0.98 (Figure~\ref{fig:si_layout}B). The width of the interval increases with $\eta$, is smaller at $A^*=0.5$ than at $A^*=0.2$ and varies less with the memory setting (Figure~\ref{fig:si_layout}A). On average the interval is 18\% wider than with the fixed layout.

The relative errors of $\DT$ and $\kappa$ are centred at zero in all settings, and their spread is largest under exponential memory with $\DT=0.2$, where the central 95\% of the relative errors of $\DT$ extends to about 20\% at $A^*=0.5$ (Figure~\ref{fig:si_layout}C and D). The relative RMSE is below 1\% for $\alpha_0$, below 5\% for $\beta$ and between 7\% and 20\% for $\alpha_1$, with the larger values at $A^*=0.5$ (Table~\ref{tab:si_layout}). The coverage of the 95\% credible interval lies between 0.89 and 0.99 for all parameters.

\begin{table}[h!]
\centering
\caption{Recovery of the parameters with a different layout for each simulated epidemic. RMSE is the root mean squared relative error of the posterior mean, multiplied by 100, and Cov is the empirical coverage of the equal-tailed 95\% credible interval.}\label{tab:si_layout}
\footnotesize
\setlength{\tabcolsep}{3.5pt}
\begin{tabular}{lcccccccccccccc}
\toprule
 & & & \multicolumn{2}{c}{$\alpha_0$} & \multicolumn{2}{c}{$\alpha_1$} & \multicolumn{2}{c}{$\beta$} & \multicolumn{2}{c}{$\kappa$} & \multicolumn{2}{c}{$\DT$} & \multicolumn{2}{c}{$\eta$}\\
\cmidrule(lr){4-5}\cmidrule(lr){6-7}\cmidrule(lr){8-9}\cmidrule(lr){10-11}\cmidrule(lr){12-13}\cmidrule(lr){14-15}
Memory & $\DT$ & $A^*$ & RMSE & Cov & RMSE & Cov & RMSE & Cov & RMSE & Cov & RMSE & Cov & RMSE & Cov\\
\midrule
Memoryless & & 0.2 & 0.2 & 0.94 & 8.6 & 0.92 & 1.9 & 0.92 & 0.8 & 0.97 & & & 1.9 & 0.96\\
 & & 0.5 & 0.7 & 0.96 & 19.7 & 0.96 & 4.2 & 0.94 & 1.0 & 0.96 & & & 1.0 & 0.95\\
\addlinespace
Power-law & 0.5 & 0.2 & 0.2 & 0.96 & 7.1 & 0.96 & 1.7 & 0.95 & 1.8 & 0.96 & 1.2 & 0.96 & 2.7 & 0.95\\
 & 0.5 & 0.5 & 0.3 & 0.96 & 11.0 & 0.95 & 2.4 & 0.95 & 0.8 & 0.96 & 0.4 & 0.96 & 0.7 & 0.95\\
 & 0.2 & 0.2 & 0.2 & 0.94 & 8.7 & 0.95 & 1.9 & 0.96 & 1.3 & 0.96 & 1.7 & 0.97 & 2.4 & 0.95\\
 & 0.2 & 0.5 & 0.6 & 0.95 & 17.5 & 0.95 & 3.8 & 0.94 & 1.6 & 0.93 & 1.4 & 0.95 & 1.0 & 0.92\\
\addlinespace
Exponential & 0.5 & 0.2 & 0.2 & 0.95 & 8.0 & 0.94 & 1.7 & 0.96 & 1.4 & 0.95 & 1.2 & 0.94 & 2.1 & 0.96\\
 & 0.5 & 0.5 & 0.7 & 0.95 & 18.2 & 0.92 & 3.9 & 0.96 & 2.2 & 0.97 & 1.5 & 0.97 & 0.9 & 0.97\\
 & 0.2 & 0.2 & 0.2 & 0.94 & 8.9 & 0.94 & 1.9 & 0.95 & 1.9 & 0.95 & 4.4 & 0.95 & 2.2 & 0.95\\
 & 0.2 & 0.5 & 0.9 & 0.96 & 19.8 & 0.96 & 4.1 & 0.95 & 5.2 & 0.94 & 10.8 & 0.93 & 1.0 & 0.94\\
\bottomrule
\end{tabular}
\end{table}

\section{Recovery under different transmission dynamics}\label{si:transmission}

Most infections in the main-text simulations come from within-patch transmission. Here we vary $\alpha_0$, $\alpha_1$ and $\beta$ so that between-patch transmission carries a larger share of infections. We define the between-patch share as the expected proportion of infections caused by the between-patch term of Eq.~(2) of the main text. We combine $\beta\in\{1.25,1.5,1.75\}$ with $\alpha_0\in\{0.7,0.5,0.2\}$, which gives between-patch shares of about 0.03, 0.33 and 0.78, and choose $\alpha_1$ for each combination so that the final attack rate stays between 0.31 and 0.36. Table~\ref{tab:si_trans_set} lists the nine resulting scenarios. Scenario 4 is the main-text scenario with power-law memory, $\DT=0.5$, $A^*=0.5$ and $\eta=0.5$, and all nine scenarios use its behavioural parameters. Since $\kappa$ is kept at its main-text value, the peak alarm level rises from 0.50 to between 0.53 and 0.63 as the between-patch share increases. All other settings are those of the main text.

We simulate 100 epidemics under each scenario and fit the generating model to each, which gives 900 MCMC analyses. For scenario 4 we reuse the epidemics and MCMC analyses of the main text. Of the 900 MCMC analyses, 899 met the convergence criterion. The analysis that did not converge came from scenario 1.

\begin{figure}[h!]
\centering
\includegraphics[width=\textwidth]{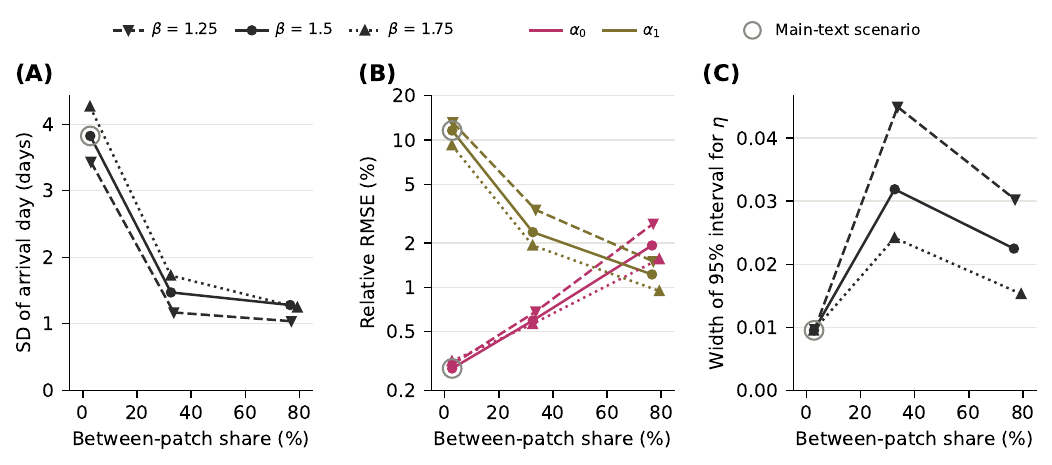}
\caption{Recovery under different transmission dynamics. The horizontal axis is the between-patch share of infections and line type indicates $\beta$. (A) Standard deviation of the arrival day across patches. (B) Relative RMSE of the posterior means of $\alpha_0$ and $\alpha_1$ on a log scale. (C) Mean width of the 95\% credible interval for $\eta$. All values are averages over the 100 epidemics of each scenario, and open grey circles mark the main-text scenario.}\label{fig:si_trans_dyn}
\end{figure}

Each transmission parameter is estimated most precisely when its route carries most of the infections (Table~\ref{tab:si_trans_dyn}, Figure~\ref{fig:si_trans_dyn}B). As the between-patch share rises from 0.03 to 0.78, the relative RMSE of $\alpha_1$ falls from between 9\% and 13\% to between 0.9\% and 1.5\%, and that of $\alpha_0$ rises from 0.3\% to between 1.6\% and 2.7\%. The parameters $\kappa$ and $\DT$ are recovered in all scenarios, and the coverage of the 95\% credible interval lies between 0.89 and 0.99 for all parameters.

The width of the 95\% credible interval for $\eta$ is 0.010 at a between-patch share of 0.03 and between 0.015 and 0.045 at the larger shares (Figure~\ref{fig:si_trans_dyn}C). With strong between-patch transmission the epidemic reaches all patches at almost the same time. The standard deviation across patches of the arrival day, the first day on which cumulative incidence reaches 0.01 of the patch population, falls from about 4 days to between 1.0 and 1.7 days (Table~\ref{tab:si_trans_set}, Figure~\ref{fig:si_trans_dyn}A), so local and external information rise together and carry less information about $\eta$. The intervals at a share of 0.78 are narrower than at 0.33, where the peak alarm level is lower (0.53 to 0.55 against 0.59 to 0.63).

\begin{table}[h!]
\centering
\caption{Scenarios of the analysis under different transmission dynamics. All scenarios use power-law memory with $\DT=0.5$, $\eta=0.5$ and $\kappa=0.0987$. The between-patch share, final attack rate, peak alarm level $A^*$ and standard deviation of the arrival day across patches are averages over the 100 simulated epidemics of each scenario, and the 2.5\% and 97.5\% quantiles of the between-patch share over these epidemics are given in brackets. Scenario 4 is the main-text scenario.}\label{tab:si_trans_set}
\small
\begin{tabular}{cccccccc}
\toprule
Scenario & $\beta$ & $\alpha_0$ & $\alpha_1$ & Between-patch share & Attack rate & $A^*$ & Arrival SD (days)\\
\midrule
1 & 1.25 & 0.7 & 0.1  & 0.030 (0.029, 0.030) & 0.35 & 0.50 & 3.4\\
2 & 1.25 & 0.5 & 1.0  & 0.336 (0.334, 0.338) & 0.33 & 0.55 & 1.2\\
3 & 1.25 & 0.2 & 2.5  & 0.771 (0.771, 0.771) & 0.36 & 0.61 & 1.0\\
\addlinespace
4 & 1.5  & 0.7 & 0.2  & 0.027 (0.027, 0.028) & 0.35 & 0.50 & 3.8\\
5 & 1.5  & 0.5 & 2.0  & 0.326 (0.323, 0.328) & 0.32 & 0.54 & 1.5\\
6 & 1.5  & 0.2 & 5.0  & 0.767 (0.766, 0.767) & 0.33 & 0.59 & 1.3\\
\addlinespace
7 & 1.75 & 0.7 & 0.4  & 0.026 (0.026, 0.027) & 0.35 & 0.50 & 4.3\\
8 & 1.75 & 0.5 & 4.0  & 0.325 (0.322, 0.328) & 0.31 & 0.53 & 1.7\\
9 & 1.75 & 0.2 & 12.0 & 0.793 (0.793, 0.794) & 0.34 & 0.63 & 1.2\\
\bottomrule
\end{tabular}
\end{table}

\begin{table}[h!]
\centering
\caption{Recovery under different transmission dynamics, with scenarios numbered as in Table~\ref{tab:si_trans_set} (100 MCMC analyses per scenario). For $\alpha_0$, $\alpha_1$, $\beta$ and $\kappa$ the entry is the relative RMSE of the posterior mean multiplied by 100. For $\DT$ and $\eta$, RMSE is the root mean squared error of the posterior mean, Cov is the coverage of the equal-tailed 95\% credible interval and Width is its mean width, with RMSE and Width multiplied by 100.}\label{tab:si_trans_dyn}
\small
\setlength{\tabcolsep}{4pt}
\begin{tabular}{ccccccccc}
\toprule
 & \multicolumn{4}{c}{Relative RMSE $\times$100} & & \multicolumn{3}{c}{$\eta$}\\
\cmidrule(lr){2-5}\cmidrule(lr){7-9}
Scenario & $\alpha_0$ & $\alpha_1$ & $\beta$ & $\kappa$ & $\DT$ RMSE & RMSE & Cov & Width\\
\midrule
1 & 0.3 & 13.2 & 3.0 & 0.9 & 0.20 & 0.21 & 0.98 & 0.97\\
2 & 0.7 & 3.4  & 0.9 & 0.5 & 0.14 & 1.29 & 0.93 & 4.49\\
3 & 2.7 & 1.5  & 0.4 & 0.3 & 0.11 & 0.79 & 0.91 & 3.02\\
\addlinespace
4 & 0.3 & 11.6 & 2.5 & 1.0 & 0.24 & 0.20 & 0.99 & 0.95\\
5 & 0.6 & 2.4  & 0.6 & 0.6 & 0.14 & 0.81 & 0.95 & 3.19\\
6 & 1.9 & 1.2  & 0.3 & 0.4 & 0.12 & 0.56 & 0.95 & 2.25\\
\addlinespace
7 & 0.3 & 9.2  & 1.8 & 1.1 & 0.24 & 0.23 & 0.97 & 0.95\\
8 & 0.6 & 1.9  & 0.4 & 0.6 & 0.16 & 0.64 & 0.93 & 2.42\\
9 & 1.6 & 0.9  & 0.2 & 0.4 & 0.11 & 0.38 & 0.97 & 1.53\\
\bottomrule
\end{tabular}
\end{table}

\section{Comparison of alarm functions in the FMD application}\label{si:alarms}

The main text uses the exponential alarm function in the FMD application. Here we also fit the power and Hill alarm functions of Table~\ref{tab:si_alarms}, each with the memoryless, power-law and exponential memory mechanisms. The shape parameter $\nu$ of the Hill alarm function has a $\Gam(1,1)$ prior, and all other settings are those of the main text. All MCMC analyses meet the convergence criterion (Table~\ref{tab:si_fmd_comp}).

\begin{table}[h!]
\centering
\caption{Alarm functions compared in the FMD application. The exponential alarm function is used in the main text.}\label{tab:si_alarms}
\begin{tabular}{lll}
\toprule
Alarm function& $A(\psi)$ & Parameters\\
\midrule
Exponential & $1-\exp(-\psi/\kappa)$ & $\kappa$\\
Power & $1-(1-\psi)^{1/\kappa}$ & $\kappa$\\
Hill & $\psi^{\nu}/(\kappa^{\nu}+\psi^{\nu})$ & $\kappa$, $\nu$\\
\bottomrule
\end{tabular}
\end{table}

\begin{table}[h!]
\centering
\caption{Model comparison in the FMD application. $p$ is the number of culling parameters and $\Delta\WAIC$ is relative to the exponential alarm function with power-law memory. WIS and Cov refer to the posterior predictive distributions of daily new infections (Infections) and of the weekly report-to-cull delay (Delay), and Total is the predicted number of infections over days 20 to 130, against 742 observed. $\Rhat$ and ESS are the largest $\Rhat$ and the smallest effective sample size over the culling parameters.}\label{tab:si_fmd_comp}
\footnotesize
\setlength{\tabcolsep}{4pt}
\begin{tabular}{llcccccccc}
\toprule
 & & & & & \multicolumn{2}{c}{Cov} & & & \\
\cmidrule(lr){6-7}
Alarm function& Memory & $p$ & $\Delta\WAIC$ & WIS & Infections & Delay & Total & $\Rhat$ & ESS\\
\midrule
Exponential & Memoryless & 3 & 138.1 & 4.18 & 0.64 & 0.27 & 515 (243, 845) & 1.001 & 9{,}235\\
 & Power-law & 4 & 0.0 & 2.83 & 0.79 & 0.60 & 766 (560, 963) & 1.002 & 1{,}243\\
 & Exponential & 4 & 10.2 & 2.83 & 0.83 & 0.60 & 752 (531, 969) & 1.000 & 4{,}227\\
\addlinespace
Power & Memoryless & 3 & 140.3 & 4.14 & 0.66 & 0.27 & 503 (244, 871) & 1.000 & 10{,}316\\
 & Power-law & 4 & $-0.4$ & 2.88 & 0.82 & 0.53 & 770 (595, 950) & 1.001 & 3{,}871\\
 & Exponential & 4 & 10.8 & 2.92 & 0.82 & 0.60 & 760 (554, 947) & 1.001 & 4{,}992\\
\addlinespace
Hill & Memoryless & 4 & 97.5 & 4.39 & 0.64 & 0.27 & 606 (273, 1{,}039) & 1.000 & 10{,}709\\
 & Power-law & 5 & 3.9 & 2.95 & 0.80 & 0.53 & 768 (560, 957) & 1.003 & 679\\
 & Exponential & 5 & 9.4 & 2.81 & 0.81 & 0.60 & 742 (514, 960) & 1.000 & 5{,}106\\
\addlinespace
Baseline & & 1 & 190.6 & 4.14 & 0.69 & 0.47 & 478 (200, 865) & 1.000 & 15{,}351\\
\bottomrule
\end{tabular}
\end{table}

\begin{table}[h!]
\centering
\caption{Posterior medians and 95\% credible intervals of the culling parameters in the FMD application. The memory parameter is $\lambda_{\mathrm{P}}$ under power-law memory and $\lambda_{\mathrm{E}}$ under exponential memory. The rows of the exponential alarm function repeat those of the main text.}\label{tab:si_fmd_post}
\small
\setlength{\tabcolsep}{3.5pt}
\begin{tabular}{llccccc}
\toprule
Alarm function & Memory & $c_0$ & $\kappa$ & $\nu$ & $\lambda_{\mathrm{P}}$ or $\lambda_{\mathrm{E}}$ & $\eta$\\
\midrule
Exponential & Memoryless & 0.419 & 0.116 &  &  & 0.759\\
 &  & (0.369, 0.468) & (0.048, 0.188) &  &  & (0.310, 0.988)\\[2pt]
 & Power-law & 0.045 & 0.073 &  & 0.262 & 0.166\\
 &  & (0.0040, 0.111) & (0.051, 0.115) &  & (0.097, 0.409) & (0.107, 0.235)\\[2pt]
 & Exponential & 0.085 & 0.125 &  & 0.007 & 0.164\\
 &  & (0.027, 0.149) & (0.097, 0.160) &  & ($<$0.001, 0.018) & (0.101, 0.238)\\
\addlinespace
Power & Memoryless & 0.420 & 0.111 &  &  & 0.684\\
 &  & (0.369, 0.471) & (0.044, 0.195) &  &  & (0.271, 0.983)\\[2pt]
 & Power-law & 0.047 & 0.074 &  & 0.269 & 0.163\\
 &  & (0.0039, 0.112) & (0.052, 0.115) &  & (0.114, 0.413) & (0.106, 0.232)\\[2pt]
 & Exponential & 0.092 & 0.130 &  & 0.008 & 0.160\\
 &  & (0.033, 0.155) & (0.100, 0.169) &  & ($<$0.001, 0.018) & (0.100, 0.233)\\
\addlinespace
Hill & Memoryless & 0.301 & 0.216 & 0.287 &  & 0.983\\
 &  & (0.189, 0.380) & (0.072, 1.03) & (0.155, 0.505) &  & (0.798, 1.000)\\[2pt]
 & Power-law & 0.100 & 0.051 & 1.50 & 0.285 & 0.158\\
 &  & (0.0065, 0.215) & (0.035, 0.086) & (0.968, 2.57) & (0.056, 0.448) & (0.099, 0.245)\\[2pt]
 & Exponential & 0.049 & 0.087 & 1.05 & 0.004 & 0.180\\
 &  & (0.0023, 0.157) & (0.069, 0.112) & (0.825, 1.49) & ($<$0.001, 0.015) & (0.105, 0.282)\\
\bottomrule
\end{tabular}
\end{table}

\begin{figure}[h!]
\centering
\includegraphics[width=\textwidth,height=0.72\textheight,keepaspectratio]{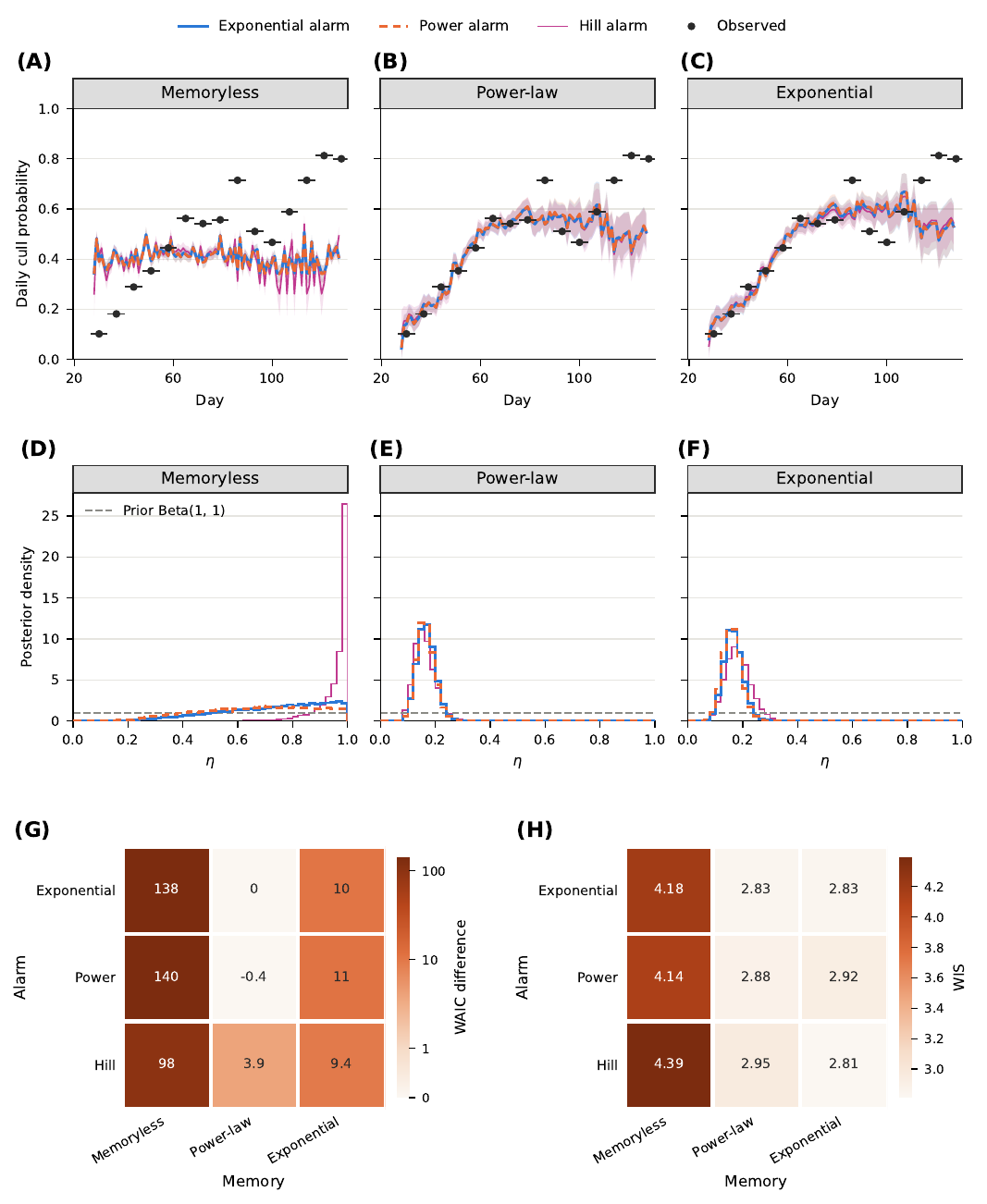}
\caption{Comparison of alarm functions in the FMD application. (A to C) Daily cull probability averaged over the IPs awaiting cull, computed from the observed reports. Lines and bands are posterior medians and 95\% intervals, and points are the observed weekly proportions of IPs culled. (D to F) Posterior densities of $\eta$, with the $\Beta(1,1)$ prior as a dashed line. (G) WAIC relative to the exponential alarm function with power-law memory. (H) WIS of daily new infections.}\label{fig:si_alarms}
\end{figure}

\begin{figure}[h!]
\centering
\includegraphics[width=\textwidth,height=0.8\textheight,keepaspectratio]{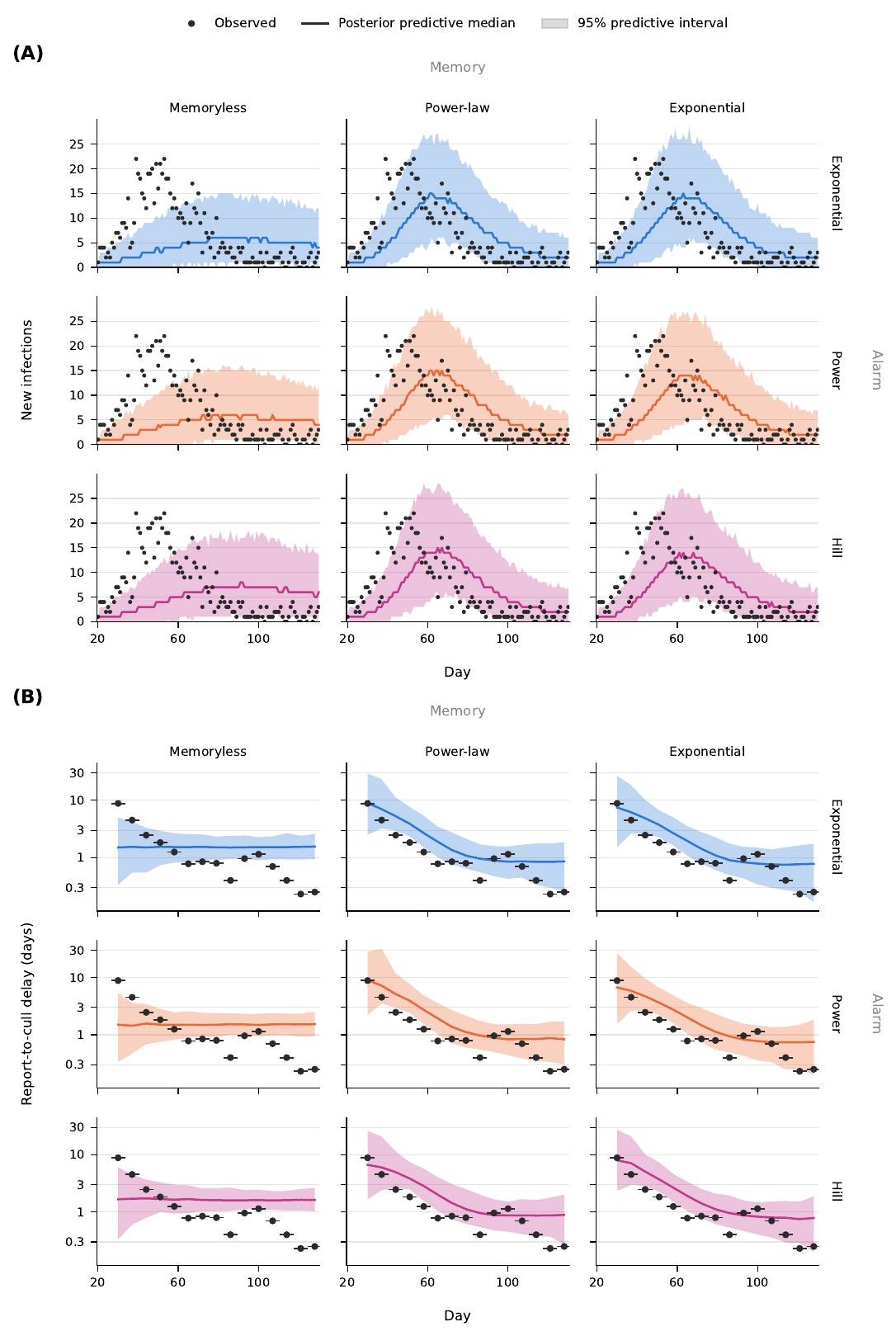}
\caption{Posterior predictive checks for the combinations of alarm function (rows) and memory (columns) in the FMD application. (A) Daily new infections. (B) Weekly report-to-cull delay on a log scale. Points are observed values, and lines and bands are medians and 95\% intervals of 500 simulated epidemics.}\label{fig:si_alarms_ppc}
\end{figure}

Memory matters much more than the form of the alarm function (Figure~\ref{fig:si_alarms}G and H, Table~\ref{tab:si_fmd_comp}). With power-law or exponential memory the three alarm functions give almost the same WAIC and WIS. Under each alarm function power-law memory has a lower WAIC than exponential memory, as in the main text, whereas the WIS of the two memory mechanisms differs by at most 0.14 and favours neither. Without memory all three alarm functions fit poorly.

The power alarm function is close to the exponential alarm function because the signal stays small, and in this range the two functions almost coincide. With memory, the extra shape parameter of the Hill alarm function does not improve the fit. Without memory, it lowers the WAIC by about 40, but the Hill model still fits much worse than the models with memory (Table~\ref{tab:si_fmd_comp}). With memory the three alarm functions therefore give the same path of the cull probability, which follows the observed acceleration of culling (Figure~\ref{fig:si_alarms}B and C), and the same predictions of daily infections and of the delay from report to cull (Figure~\ref{fig:si_alarms_ppc}). Without memory the cull probability stays flat and none of the alarm functions reproduces the decline of the delay.

The estimates of the behavioural parameters do not depend on the alarm function either. With memory the posterior of $\eta$ concentrates around 0.17 under all three alarm functions (Figure~\ref{fig:si_alarms}E and F, Table~\ref{tab:si_fmd_post}). Without memory the posterior of $\eta$ is wide or sits near 1, and these models do not reproduce the acceleration of culling. The conclusions of the main text therefore hold for all three alarm functions.

\section{Time-varying spark and a step in culling in the FMD application}\label{si:extensions}

In the main text $\Mpl$ predicts too few infections in the first weeks of the window and too many later, and the observed delay from report to cull keeps falling from mid-May while the predicted delay levels off. We examine each misfit with one extension of $\Mpl$ (Table~\ref{tab:si_ext_models}). $\Ms$ replaces the constant spark with a pulse that decays to a constant level. In the first days of the window farms were infected while no IP in Cumbria was yet infectious, and a constant spark cannot produce these infections. $\Mc$ adds a constant to the culling hazard from day 104 (16 May 2001), the start of the week from which the observed delay falls from about one day to about a quarter of a day. $\Msc$ combines both. The new parameters have $\Gam(1,1)$ priors, and all other settings are those of the main text.

The spark enters only the transmission likelihood and the step only the culling likelihood, so $\Msc$ uses the transmission posterior of $\Ms$ and the culling posterior of $\Mc$ without a further MCMC analysis. We compare transmission models and culling models by the WAIC of their own likelihood, and all four models by posterior predictive checks. All MCMC analyses meet the convergence criterion.

\begin{table}[h!]
\centering
\caption{Models in the additional analysis of the FMD application. The spark $\epsilon(t)$ replaces $\epsilon$ in the transmission model of the main text, and the daily cull probability is $q_i(t)=1-\exp\{-\mu_i(t)\}$ with culling hazard $\mu_i(t)$. Time $t$ is in days, with day 0 on 1 February 2001.}\label{tab:si_ext_models}
\small
\begin{tabular}{llll}
\toprule
Model & Spark $\epsilon(t)$ & Culling hazard $\mu_i(t)$ & Added parameters\\
\midrule
$\Mpl$ & $\epsilon$ & $c_0+\psi_i(t)/\kappa$ & \\
$\Ms$ & $\epsilon_0+\epsilon_1e^{-\rho(t-20)}$ & $c_0+\psi_i(t)/\kappa$ & $\epsilon_1$, $\rho$\\
$\Mc$ & $\epsilon$ & $c_0+\psi_i(t)/\kappa+c_1\mathbf{1}\{t\ge104\}$ & $c_1$\\
$\Msc$ & $\epsilon_0+\epsilon_1e^{-\rho(t-20)}$ & $c_0+\psi_i(t)/\kappa+c_1\mathbf{1}\{t\ge104\}$ & $\epsilon_1$, $\rho$, $c_1$\\
\bottomrule
\end{tabular}
\end{table}

\begin{table}[h!]
\centering
\caption{Model comparison in the additional analysis of the FMD application. $\Delta\WAIC$ is the WAIC of the transmission or the culling likelihood relative to $\Mpl$. WIS, Cov and Total are defined as in Table~\ref{tab:si_fmd_comp}.}\label{tab:si_ext_comp}
\small
\setlength{\tabcolsep}{4pt}
\begin{tabular}{lcccccc}
\toprule
 & \multicolumn{2}{c}{$\Delta\WAIC$} & & \multicolumn{2}{c}{Cov} & \\
\cmidrule(lr){2-3}\cmidrule(lr){5-6}
Model & Transmission & Culling & WIS & Infections & Delay & Total\\
\midrule
$\Mpl$ & 0.0 & 0.0 & 2.83 & 0.79 & 0.60 & 766 (560, 963)\\
$\Ms$ & $-28.8$ & 0.0 & 1.47 & 0.97 & 0.93 & 795 (590, 998)\\
$\Mc$ & 0.0 & $-10.9$ & 2.91 & 0.79 & 0.60 & 756 (542, 965)\\
$\Msc$ & $-28.8$ & $-10.9$ & 1.59 & 0.98 & 0.93 & 806 (578, 1{,}024)\\
\bottomrule
\end{tabular}
\end{table}

\begin{table}[h!]
\centering
\caption{Posterior medians and 95\% credible intervals in the additional analysis of the FMD application. The transmission parameters of $\Msc$ are those of $\Ms$ and its culling parameters are those of $\Mc$.}\label{tab:si_ext_post}
\small
\begin{tabular}{lcc}
\toprule
\multicolumn{3}{l}{\textit{Transmission}}\\
 & $\Mpl$ & $\Ms$\\
\midrule
$\epsilon$ or $\epsilon_0$, $\times10^{4}$ & 1.39 (0.95, 1.91) & 0.59 (0.20, 1.10)\\
$\alpha_0$ & 0.094 (0.077, 0.112) & 0.092 (0.076, 0.110)\\
$\alpha_1$ & 0.220 (0.160, 0.294) & 0.210 (0.154, 0.281)\\
$\beta$ & 1.92 (1.78, 2.05) & 1.87 (1.74, 2.00)\\
$\epsilon_1$, $\times10^{4}$ &  & 12.7 (5.7, 30.2)\\
$\rho$ &  & 0.325 (0.149, 0.702)\\
\midrule
\multicolumn{3}{l}{\textit{Culling}}\\
 & $\Mpl$ & $\Mc$\\
\midrule
$c_0$ & 0.045 (0.004, 0.111) & 0.030 (0.002, 0.089)\\
$\kappa$ & 0.073 (0.051, 0.115) & 0.058 (0.041, 0.088)\\
$\lambda_{\mathrm{P}}$ & 0.262 (0.097, 0.409) & 0.393 (0.226, 0.553)\\
$\eta$ & 0.166 (0.107, 0.235) & 0.178 (0.116, 0.257)\\
$c_1$ &  & 0.635 (0.247, 1.126)\\
\bottomrule
\end{tabular}
\end{table}

\begin{figure}[h!]
\centering
\includegraphics[width=\textwidth,height=0.72\textheight,keepaspectratio]{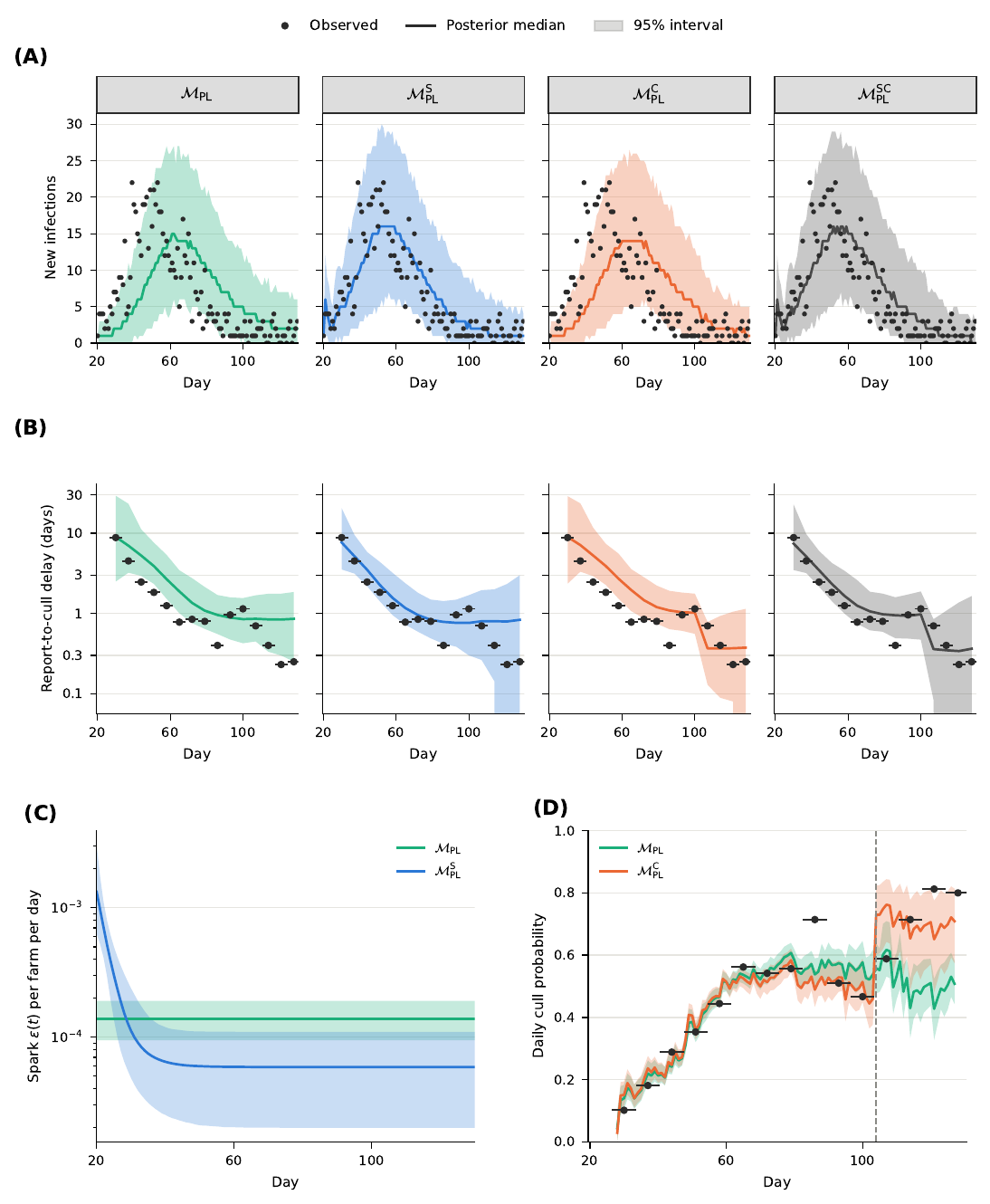}
\caption{Additional analysis of the FMD application. (A) Daily new infections. (B) Weekly report-to-cull delay on a log scale. In A and B points are observed values, and lines and bands are medians and 95\% intervals of 500 simulated epidemics. (C) Spark term under $\Mpl$ and $\Ms$ on a log scale. (D) Daily cull probability averaged over the IPs awaiting cull under $\Mpl$ and $\Mc$, with the observed weekly proportions of IPs culled as points and day 104 as a dashed line. Lines and bands in C and D are posterior medians and 95\% intervals.}\label{fig:si_ext}
\end{figure}

The spark pulse removes most of the timing error of $\Mpl$ (Figure~\ref{fig:si_ext}A, Table~\ref{tab:si_ext_comp}). It lowers the transmission WAIC by 29 and halves the WIS of daily new infections. The pulse starts about twenty times above the constant level and halves in about two days, so it acts mainly in the first two weeks of the window (Figure~\ref{fig:si_ext}C, Table~\ref{tab:si_ext_post}). 

Adding the culling step lowers the WAIC of the culling likelihood by 11, and under $\Mc$ the predicted delay in the last three weeks matches the observed level (Figure~\ref{fig:si_ext}B and D). In $\Mc$ the step represents part of the acceleration of culling at the end of the window, so less of this acceleration is attributed to the alarm function. The estimated memory is correspondingly shorter, with a posterior median of $\lambda_{\mathrm{P}}$ of 0.393 (95\% credible interval 0.226 to 0.553) against 0.262 (0.097 to 0.409) under $\Mpl$ (Table~\ref{tab:si_ext_post}). $\Msc$ reproduces both the early infections and the late delays.

The posterior of $\eta$ is almost the same under all four models (Table~\ref{tab:si_ext_post}), so the conclusion that the alarm function responds mainly to reports in other parishes does not depend on these misfits.

\section{Supplementary Tables}\label{si:tables}

\begin{table}[h!]
\centering
\caption{Recovery of $\eta$ with the fixed layout of the main text. For each scenario, entries are the root mean squared error of the posterior mean (RMSE), the empirical coverage of the equal-tailed 95\% credible interval (Cov) and the mean width of that interval (Width). RMSE and Width are multiplied by 100.}\label{tab:si_eta}
\small
\setlength{\tabcolsep}{4pt}
\begin{tabular}{lcccccccccccc}
\toprule
 & & & \multicolumn{3}{c}{$\eta=0.2$} & \multicolumn{3}{c}{$\eta=0.5$} & \multicolumn{3}{c}{$\eta=0.8$}\\
\cmidrule(lr){4-6}\cmidrule(lr){7-9}\cmidrule(lr){10-12}
Memory & $\DT$ & $A^*$ & RMSE & Cov & Width & RMSE & Cov & Width & RMSE & Cov & Width\\
 & &  & $\times$100 & & $\times$100 & $\times$100 & & $\times$100 & $\times$100 & & $\times$100\\
\midrule
Memoryless  &     & 0.2 & 0.53 & 0.95 & 2.00 & 0.65 & 0.94 & 2.59 & 0.79 & 0.98 & 3.44\\
            &     & 0.5 & 0.15 & 0.96 & 0.57 & 0.40 & 0.95 & 1.66 & 0.63 & 0.98 & 2.97\\
\addlinespace
Power-law   & 0.5 & 0.2 & 0.72 & 0.91 & 2.53 & 0.69 & 0.93 & 2.69 & 0.81 & 0.92 & 3.29\\
            & 0.5 & 0.5 & 0.16 & 0.92 & 0.57 & 0.20 & 0.99 & 0.95 & 0.38 & 0.97 & 1.58\\
            & 0.2 & 0.2 & 0.56 & 0.96 & 2.23 & 0.77 & 0.93 & 2.69 & 0.96 & 0.94 & 3.56\\
            & 0.2 & 0.5 & 0.19 & 0.94 & 0.69 & 0.44 & 0.93 & 1.57 & 0.61 & 0.98 & 2.59\\
\addlinespace
Exponential & 0.5 & 0.2 & 0.57 & 0.94 & 2.16 & 0.71 & 0.93 & 2.62 & 0.82 & 0.95 & 3.49\\
            & 0.5 & 0.5 & 0.11 & 0.97 & 0.54 & 0.34 & 0.98 & 1.59 & 0.60 & 0.97 & 2.51\\
            & 0.2 & 0.2 & 0.55 & 0.94 & 2.07 & 0.74 & 0.91 & 2.62 & 1.03 & 0.93 & 3.52\\
            & 0.2 & 0.5 & 0.14 & 0.99 & 0.57 & 0.46 & 0.96 & 1.77 & 0.74 & 0.98 & 2.94\\
\bottomrule
\end{tabular}
\end{table}

\begin{table}[h!]
\centering
\caption{Recovery of $\kappa$ and $\DT$, pooled over the three values of $\eta$. Entries are defined as in Table~\ref{tab:si_eta}. For $\kappa$, RMSE and Width are divided by the true value and multiplied by 100. For $\DT$, RMSE and Width are multiplied by 100, and $\DT$ is computed from the posterior draws of $\lambda_{\mathrm{P}}$ or $\lambda_{\mathrm{E}}$.}\label{tab:si_mem}
\small
\begin{tabular}{lcccccccc}
\toprule
 & & & \multicolumn{3}{c}{$\kappa$} & \multicolumn{3}{c}{$\DT$}\\
\cmidrule(lr){4-6}\cmidrule(lr){7-9}
Memory & $\DT$ & $A^*$ & RMSE & Cov & Width & RMSE & Cov & Width\\
 & &  & $\times$100 & & $\times$100 & $\times$100 & & $\times$100\\
\midrule
Memoryless  &     & 0.2 & 0.9 & 0.96 & 3.6  &      &      & \\
            &     & 0.5 & 1.0 & 0.96 & 4.1  &      &      & \\
\addlinespace
Power-law   & 0.5 & 0.2 & 2.1 & 0.94 & 8.2  & 0.73 & 0.94 & 2.72\\
            & 0.5 & 0.5 & 1.1 & 0.95 & 4.0  & 0.25 & 0.93 & 0.91\\
            & 0.2 & 0.2 & 1.6 & 0.95 & 6.1  & 0.46 & 0.93 & 1.68\\
            & 0.2 & 0.5 & 1.8 & 0.95 & 6.5  & 0.31 & 0.95 & 1.18\\
\addlinespace
Exponential & 0.5 & 0.2 & 1.8 & 0.95 & 7.0  & 0.73 & 0.97 & 2.93\\
            & 0.5 & 0.5 & 2.1 & 0.96 & 8.3  & 0.73 & 0.93 & 2.70\\
            & 0.2 & 0.2 & 2.2 & 0.98 & 8.9  & 1.04 & 0.97 & 4.27\\
            & 0.2 & 0.5 & 4.5 & 0.96 & 18.0 & 1.81 & 0.95 & 7.49\\
\bottomrule
\end{tabular}
\end{table}

\begin{table}[h!]
\centering
\caption{Recovery of the transmission parameters, pooled over the three values of $\eta$. Entries are defined as in Table~\ref{tab:si_eta}, with RMSE and Width divided by the true value and multiplied by 100.}\label{tab:si_trans}
\small
\setlength{\tabcolsep}{4pt}
\begin{tabular}{lcccccccccccc}
\toprule
 & & & \multicolumn{3}{c}{$\alpha_0$} & \multicolumn{3}{c}{$\alpha_1$} & \multicolumn{3}{c}{$\beta$}\\
\cmidrule(lr){4-6}\cmidrule(lr){7-9}\cmidrule(lr){10-12}
Memory & $\DT$ & $A^*$ & RMSE & Cov & Width & RMSE & Cov & Width & RMSE & Cov & Width\\
 & &  & $\times$100 & & $\times$100 & $\times$100 & & $\times$100 & $\times$100 & & $\times$100\\
\midrule
Memoryless  &     & 0.2 & 0.2 & 0.93 & 0.7 & 7.9  & 0.92 & 28.8 & 1.7 & 0.93 & 6.3\\
            &     & 0.5 & 0.7 & 0.97 & 2.7 & 18.1 & 0.95 & 72.3 & 4.5 & 0.95 & 18.1\\
\addlinespace
Power-law   & 0.5 & 0.2 & 0.2 & 0.94 & 0.7 & 7.6  & 0.95 & 28.6 & 1.7 & 0.93 & 6.1\\
            & 0.5 & 0.5 & 0.3 & 0.94 & 1.1 & 11.3 & 0.93 & 43.5 & 2.4 & 0.95 & 9.6\\
            & 0.2 & 0.2 & 0.2 & 0.96 & 0.7 & 7.5  & 0.95 & 28.7 & 1.6 & 0.93 & 6.3\\
            & 0.2 & 0.5 & 0.6 & 0.94 & 2.1 & 16.8 & 0.93 & 63.3 & 4.0 & 0.95 & 15.5\\
\addlinespace
Exponential & 0.5 & 0.2 & 0.2 & 0.94 & 0.7 & 7.2  & 0.93 & 28.6 & 1.6 & 0.94 & 6.3\\
            & 0.5 & 0.5 & 0.6 & 0.95 & 2.2 & 15.3 & 0.95 & 62.5 & 3.9 & 0.95 & 15.6\\
            & 0.2 & 0.2 & 0.2 & 0.95 & 0.7 & 7.6  & 0.94 & 28.8 & 1.7 & 0.93 & 6.4\\
            & 0.2 & 0.5 & 0.8 & 0.93 & 3.0 & 16.8 & 0.97 & 71.9 & 4.5 & 0.96 & 17.8\\
\bottomrule
\end{tabular}
\end{table}

\begin{table}[h!]
\centering
\caption{Model selection and convergence in the misspecification study. Each entry is computed over the 100 epidemics simulated from the generating model (rows) and fitted with each model (columns). The WAIC selection rate is the proportion of epidemics in which the fitted model has the lowest WAIC among the converged MCMC chains.}\label{tab:si_misspec_sel}
\small
\begin{tabular}{lcccc}
\toprule
 & \multicolumn{4}{c}{Fitted model}\\
\cmidrule(lr){2-5}
Generating model & Baseline & Memoryless & Power-law & Exponential\\
\midrule
\multicolumn{5}{l}{\textit{WAIC selection rate}}\\
Baseline & 0.98 & 0.02 & 0.00 & 0.00\\
Memoryless & 0.00 & 0.99 & 0.01 & 0.00\\
Power-law & 0.00 & 0.00 & 1.00 & 0.00\\
Exponential & 0.00 & 0.00 & 0.00 & 1.00\\
\addlinespace
\multicolumn{5}{l}{\textit{Convergence rate}}\\
Baseline & 1.00 & 1.00 & 1.00 & 1.00\\
Memoryless & 0.87 & 1.00 & 0.12 & 0.02\\
Power-law & 0.78 & 0.90 & 1.00 & 1.00\\
Exponential & 0.92 & 1.00 & 1.00 & 1.00\\
\bottomrule
\end{tabular}
\end{table}

\begin{table}[h!]
\centering
\caption{Posterior predictive performance in the misspecification study, averaged over the converged MCMC chains. WIS is the weighted interval score of daily new infections in the whole population (Total) and in each patch (Patch), and relative WIS divides it by the WIS of the generating model on the same epidemic. Cov is the proportion of daily observations inside the central 95\% predictive interval. Cells with a convergence rate below 0.5 are not shown.}\label{tab:si_misspec_ppc}
\small
\setlength{\tabcolsep}{4pt}
\begin{tabular}{llcccccc}
\toprule
 & & \multicolumn{2}{c}{WIS} & \multicolumn{2}{c}{Relative WIS} & \multicolumn{2}{c}{Cov}\\
\cmidrule(lr){3-4}\cmidrule(lr){5-6}\cmidrule(lr){7-8}
Generating & Fitted & Total & Patch & Total & Patch & Total & Patch\\
\midrule
Baseline & Baseline & 1{,}623 & 203 & 1.00 & 1.00 & 0.97 & 0.97\\
 & Memoryless & 1{,}644 & 205 & 1.04 & 1.01 & 0.96 & 0.96\\
 & Power-law & 1{,}664 & 206 & 1.06 & 1.02 & 0.96 & 0.96\\
 & Exponential & 1{,}651 & 205 & 1.05 & 1.01 & 0.96 & 0.96\\
\addlinespace
Memoryless & Baseline & 9{,}636 & 477 & 120 & 24.5 & 0.00 & 0.16\\
 & Memoryless & 82.8 & 19.7 & 1.00 & 1.00 & 0.97 & 0.96\\
 & Power-law & \multicolumn{6}{c}{Not shown}\\
 & Exponential & \multicolumn{6}{c}{Not shown}\\
\addlinespace
Power-law & Baseline & 18{,}296 & 1{,}245 & 59.2 & 19.9 & 0.03 & 0.23\\
 & Memoryless & 14{,}929 & 1{,}235 & 49.1 & 19.9 & 0.05 & 0.30\\
 & Power-law & 350 & 64.6 & 1.00 & 1.00 & 0.98 & 0.96\\
 & Exponential & 1{,}414 & 138 & 4.41 & 2.16 & 0.55 & 0.91\\
\addlinespace
Exponential & Baseline & 11{,}515 & 571 & 120 & 24.1 & 0.00 & 0.16\\
 & Memoryless & 369 & 43.7 & 3.82 & 1.83 & 0.35 & 0.82\\
 & Power-law & 217 & 28.6 & 2.26 & 1.19 & 0.69 & 0.94\\
 & Exponential & 102 & 24.1 & 1.00 & 1.00 & 0.97 & 0.96\\
\bottomrule
\end{tabular}
\end{table}

\clearpage
\section{Supplementary Figures}\label{si:figures}

\begin{figure}[h!]
\centering
\includegraphics[width=\textwidth]{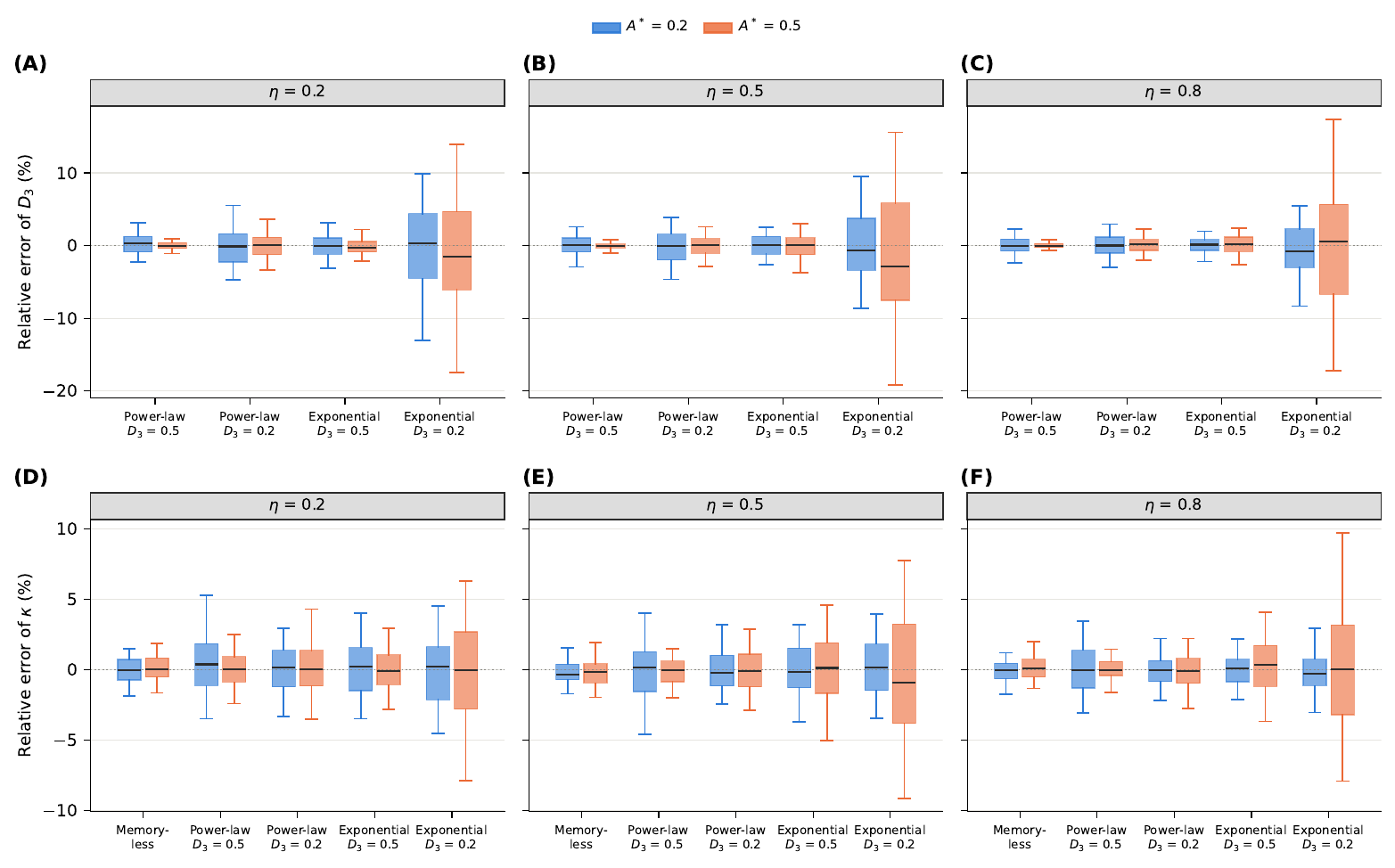}
\caption{Relative error of the posterior mean of $\DT$ (A to C) and $\kappa$ (D to F) in the simulation study, for each value of $\eta$. Boxes span the interquartile range and whiskers the 2.5\% and 97.5\% quantiles. Colour indicates $A^*$.}\label{fig:si_byeta}
\end{figure}

\begin{figure}[h!]
\centering
\includegraphics[width=0.5\textwidth]{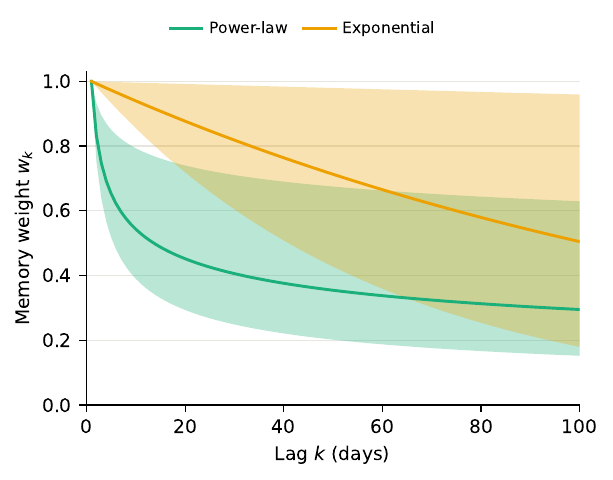}
\caption{Memory weights $w_k$ in the FMD application under $\Mpl$ and $\Mex$. Lines and bands are posterior medians and central 95\% intervals. }\label{fig:si_fmd_memory}
\end{figure}

\end{document}